\documentclass[11pt,a4paper]{article}
\usepackage[margin=24mm]{geometry}
\usepackage{amsmath,amssymb,booktabs,graphicx,float,multirow,microtype}
\usepackage[font=small,labelfont=bf]{caption}
\usepackage[hidelinks]{hyperref}
\hypersetup{pdfauthor={Ziqi Zhang},pdftitle={Flight-Aware Pricing for Voltage Stability Margin Support in Low-Altitude Aircraft Charging Networks}}
\newsavebox{\panelbox}
\newcommand{\tablepanel}[1]{%
  \sbox{\panelbox}{\footnotesize #1}%
  \ifdim\wd\panelbox>\linewidth
    \resizebox{\linewidth}{!}{\usebox{\panelbox}}%
  \else
    \usebox{\panelbox}%
  \fi\par}
\title{\bfseries Flight-Aware Pricing for Voltage Stability Margin Support in Low-Altitude Aircraft Charging Networks}
\author{Ziqi Zhang\\[4pt]
\small College of Automation Engineering, Nanjing University of Aeronautics and Astronautics\\
\small Nanjing 211100, China\\
\small\href{mailto:1124562662@qq.com}{\texttt{1124562662@qq.com}}}
\date{}
\begin{document}
\maketitle
\begin{abstract}
An electric aircraft can sometimes recharge at several vertiports after a
flight. An inexpensive charging site may also be electrically weak, so the
choice of site can reduce the loadability margin of a distribution feeder.
We study how a distribution system operator can price this effect while
leaving charging decisions to the fleet operator. The grid operator estimates
the sensitivity of the loading margin to charging and reactive power at each
site. The fleet operator schedules replenishment subject to flight windows,
route alternatives, and inverter limits. In a four-vertiport benchmark,
pricing active power, reactive support, and reserved inverter capacity
raises the minimum estimated margin from 0.9146 to 1.1577, above the target
of 1.08, while meeting all task energy requirements. On a 33-bus feeder,
the fleet moves about 58\% of its charging demand to stronger sites under an
active-power price signal. The resulting margin is 0.7381, compared with
0.6488 for fixed sites under the same price. Across 39 selected stress
cases, the one-cut and adaptive two-cut pricing procedures meet the
margin target in 9 and 29 cases, respectively.
\end{abstract}


\section{Introduction}

Electric low-altitude aircraft and vertiport charging networks are expected to
connect large, temporally concentrated charging demand to distribution systems.
Recent vertiport infrastructure studies have already emphasized that aircraft
charging requirements must be coordinated with local electric power availability
and grid upgrades \cite{solanki2023vertiport}.
Unlike a conventional stationary storage unit, an aircraft's grid connection is
not fixed. It is determined by the flight task, the feasible route network, the
arrival time, the available charging window, and reserve requirements for the
next flight. This creates a new distribution-system coupling: aircraft charging
is a spatiotemporal load whose feasible relocation is governed by transportation
constraints.

Most grid studies of flexible charging focus on energy cost, voltage limits,
thermal constraints, losses, or generic vehicle-to-grid dispatch. These are
necessary but incomplete for distribution feeders that operate near
voltage-stability boundaries. Classical voltage stability is commonly assessed
by P--V curves and continuation power flow (CPF), where the system loading is
scaled until a nose point or loadability boundary is reached
\cite{ajjarapu1992cpf,kundur1994,dobson1992voltage}. A charging plan that
satisfies a pointwise lower voltage limit can still consume substantial
loadability margin. Conversely, a mobile charging fleet may improve the margin
by shifting charging away from weak electrical locations or by reserving
inverter capacity for reactive support.

We ask whether a distribution system operator (DSO) can make the value of
charging at a stronger site visible to a fleet operator that minimizes its
own costs. Building on distribution locational marginal pricing
(DLMP)~\cite{li2014dlmp,papavasiliou2018dlmp}, we introduce a
voltage stability margin (VSM) signal for each vertiport and time period.
The DSO updates the signal using estimates of the local change in loadability.
The fleet operator chooses where and when to recharge and how much inverter
capacity to offer. The term \emph{bilevel} describes this sequence of decisions.
Interpreting the proposed incentives as equilibrium prices would require
additional analysis.

First, we link the feasible recharge locations and time windows of each
flight task to both the operating point and the direction of load growth
used to measure VSM. Second, we distinguish reactive power delivered now
from headroom reserved for later use and model their competition with
charging for inverter capacity. Third, we compare fixed and flexible
charging locations under common prices and test how often local
approximations lead to feasible dispatches when checked with nonlinear
power flow.

\section{Flight-Aware Voltage-Stability Margin}

\subsection{Aircraft-induced operating load}

Let $\mathcal{P}$ be the set of vertiports, $\mathcal{B}$ the set of distribution
buses, and $\psi(p)$ the bus connected to vertiport $p$. At time $t$, aircraft
charging, discharging, and reactive support contribute
\begin{align}
\Delta P_{i,t}&=\sum_{p:\psi(p)=i}
(P_{p,t}^{\mathrm{ch}}-P_{p,t}^{\mathrm{dis}}),\\
\Delta Q_{i,t}&=\sum_{p:\psi(p)=i}
(\alpha^{\mathrm{ch}}P_{p,t}^{\mathrm{ch}}-Q_{p,t}^{\mathrm{sup}}).
\end{align}
Here $\alpha^{\mathrm{ch}}$ is the ratio of reactive to active charging
demand and positive $Q^{\mathrm{sup}}$ denotes capacitive injection.
The benchmark limits net export at each non-slack bus. In the numerical
units of each network, the screen uses
\begin{align}
P_{i,t}^{0}&=\max\{P_{i,t}^{\mathrm{base}}+\Delta P_{i,t},0\},&
Q_{i,t}^{0}&=\max\{Q_{i,t}^{\mathrm{base}}+\Delta Q_{i,t},-0.05\},\\
dP_{i,t}&=\max\{P_{i,t}^{0},10^{-4}\},&
dQ_{i,t}&=\max\{Q_{i,t}^{\mathrm{base}}+[\Delta Q_{i,t}]_+,10^{-4}\},
\end{align}
where $[z]_+=\max\{z,0\}$. All four quantities are zero at the slack bus.
A net capacitive contribution reduces the initial reactive load down to
the stated floor. Its magnitude does not grow with the loading parameter.

For each dispatch and time period, the P--V loading path is
\begin{align}
P_{i,t}(\lambda) &= P_{i,t}^{0}+\lambda dP_{i,t},\\
Q_{i,t}(\lambda) &= Q_{i,t}^{0}+\lambda dQ_{i,t}.
\end{align}
We denote the largest accepted loading increment along this path by
$\mathrm{VSM}_t=\lambda_t^{\max}$ and report the minimum over the scheduling
horizon. This dimensionless increment depends on both the dispatch and
the assumed direction of additional demand.

\subsection{CPF-style loadability screen}

The numerical implementation solves an AC power flow at the current operating
point, then increases $\lambda$ along the loading direction using warm-started
Newton power flows. The boundary is detected by non-convergence, a low-voltage
branch threshold, or a near-singular power-flow Jacobian. The last feasible
interval is refined by bisection. This produces P--V curve points and a
loadability-margin estimate for every time period.

For the four-vertiport and 33-bus benchmarks the step sizes are 0.06 and
0.05, respectively, with search limits of 3.0 and 2.4. The voltage floor
is 0.55 p.u. and the minimum singular value threshold is $2\times10^{-3}$.
The floor is a numerical stopping criterion. Operating voltage limits are
evaluated separately. We compare the screen with independent pseudo-arclength
predictor-corrector CPF traces at selected binding times, interpolating the
loading parameter at the same voltage floor.

\section{Bilevel VSM Support Mechanism}

\subsection{Upper-level DSO signal}

The DSO requires
\begin{equation}
\lambda_{t}^{\max}\ge \rho^{\mathrm{VSM}}, \quad \forall t.
\end{equation}
Writing $h_t=\rho^{\mathrm{VSM}}-\lambda_t^{\max}\le 0$, the scarcity multiplier
is updated by a primal-dual scarcity rule
\begin{equation}
\mu_{t}^{k+1} =
\left[
\mu_t^{k}+\alpha^{\mu}
\left(\rho^{\mathrm{VSM}}-\lambda_{t}^{\max,k}\right)
\right]_+ .
\end{equation}
The active charging price component at vertiport $p$ is
\begin{equation}
\Pi_{p,t}^{\mathrm{VSM},P} =
\max\left(
-\mu_t^{k+1}
\frac{\partial \lambda_t^{\max}}
{\partial P_{p,t}^{\mathrm{ch}}},
0
\right),
\end{equation}
and the reactive support payment is
\begin{equation}
\Pi_{p,t}^{\mathrm{VSM},Q} =
\max\left(
\mu_t^{k+1}
\frac{\partial \lambda_t^{\max}}
{\partial Q_{p,t}^{\mathrm{sup}}},
0
\right).
\end{equation}
The DSO also offers an inverter-headroom reserve payment
$\Pi_{p,t}^{\mathrm{res}}$ for capacity that remains available for voltage
support. In the implementation it is proportional to the local reactive
loadability value, so the reserve product is concentrated at locations where
headroom has positive VSM value.
The full finite-difference (FD) procedure perturbs one charging or reactive
support decision at a time by $10^{-3}$ in network power units and recomputes
the loading path. In the four-vertiport benchmark the initial multiplier
and VSM price components are zero, $\alpha^\mu=160$, and the reserve
offer is 45\% of the uncapped reactive payment. The respective caps on
charging, reactive support, and reserve prices are 220, 160, and 80 in
benchmark price units. Each update retains 62\% of the previous price
and applies 38\% of the capped signal.

Over seven iterations the DSO records the dispatch and prices at each step.
Among dispatches meeting the margin target it selects the one with the
smallest operator objective at its own prices. If none qualifies, it selects
the largest minimum margin. Since transfers vary with prices, this rule
provides no guarantee of minimum system cost.

\subsection{Lower-level aircraft operator}

Let $\mathcal{M}$ be the set of delivery tasks. Each task $m$ has an origin
vertiport $o_m$, destination vertiport $d_m$, release time $r_m$, deadline
$\bar t_m$, payload $w_m$, service revenue $\Gamma_m$, flight energy
$E_m^{\mathrm{fly}}$, and safety reserve $E_m^{\mathrm{res}}$. The post-mission
replenishment requirement is
\begin{equation}
E_m^{\mathrm{req}} = E_m^{\mathrm{fly}} + E_m^{\mathrm{res}}.
\end{equation}
The task may recharge at a set of flight-feasible vertiports
$\mathcal{P}_m^{\mathrm{cand}}$, with reroute or delay cost
$c_{m,p}^{\mathrm{route}}$. The binary assignment is relaxed to a continuous
fleet-flow variable $x_{m,p,t}$ denoting the amount of task energy replenished
at vertiport $p$ and time $t$.

The model permits a task's energy to be split across feasible sites.
We use one-hour intervals, so energy and average power have the same
numerical value in consistent units. The operator minimizes the following cost.

\begin{align}
\min \quad &
\sum_{m,p,t}
\left(\pi_{p,t}^{E}+\Pi_{p,t}^{\mathrm{VSM},P}
{}+c^{\mathrm{hand}}+c_{m,p}^{\mathrm{route}}\right)
x_{m,p,t}
\nonumber\\
&+
\sum_{p,t}
\left(c^{\mathrm{bat}}-\eta^{\mathrm{dis}}\pi_{p,t}^{E}
 -\Pi_{p,t}^{\mathrm{VSM},P}-\Pi_{p,t}^{\mathrm{res}}\right)
P_{p,t}^{\mathrm{dis}}
\nonumber\\
&+
\sum_{p,t}
\left(c^{Q}-\Pi_{p,t}^{\mathrm{VSM},Q}\right)
Q_{p,t}^{\mathrm{sup}}
\nonumber\\
&+
\sum_{p,t}
\left(c^{R}-\Pi_{p,t}^{\mathrm{res}}\right)
R_{p,t}^{\mathrm{head}}.
\end{align}
Here $\pi^E$ is the energy price. The handling, battery, reactive support,
and reserve cost coefficients $(c^{\mathrm{hand}},c^{\mathrm{bat}},c^Q,c^R)$
are $(0.35,20,5.5,0.75)$ in the benchmark, and $\eta^{\mathrm{dis}}=0.72$
scales the energy credit for discharge. The reserve price also credits
discharge in this tariff. Removing that payment can therefore change both
discharge and headroom. Nonnegative allocations satisfy
\begin{equation}
\sum_{p\in\mathcal{P}_m^{\mathrm{cand}}}
\sum_{t=r_m}^{\bar t_m} x_{m,p,t}
= E_m^{\mathrm{req}}, \quad \forall m,
\end{equation}
with $x_{m,p,t}=0$ outside the task's feasible vertiport set and time window.
The active charging at each vertiport is aggregated from the task replenishment
flows,
\begin{equation}
P_{p,t}^{\mathrm{ch}}=\sum_m x_{m,p,t},
\end{equation}
and station and reserve constraints are
\begin{align}
0 &\le P_{p,t}^{\mathrm{ch}}\le \overline P_{p,t}^{\mathrm{ch}},\\
0 &\le P_{p,t}^{\mathrm{dis}}\le \overline P_{p,t}^{\mathrm{dis}},\\
\sum_t P_{p,t}^{\mathrm{dis}} &\le \overline E_p^{\mathrm{dis}}.
\end{align}
The last inequality is a port-level discharge safety budget: only energy above
the aircraft mission and reserve requirement can be used for routine grid
arbitrage. The inverter headroom constraint is
\begin{equation}
P_{p,t}^{\mathrm{ch}} + P_{p,t}^{\mathrm{dis}} + Q_{p,t}^{\mathrm{sup}}
+R_{p,t}^{\mathrm{head}}
\le \overline S_{p,t}^{\mathrm{inv}},
\end{equation}
with $0\le Q_{p,t}^{\mathrm{sup}}\le \overline Q_{p,t}$ and
$0\le R_{p,t}^{\mathrm{head}}\le \overline Q_{p,t}$. Thus actual reactive
support and reserved headroom both consume converter capacity that could
otherwise be used for charging or discharge. This retains the essential
route-grid coupling while keeping the lower level convex and transparent.
Delivery service revenues are constant for the compulsory task set in the
benchmark and are therefore reported in the physical cost audit rather than
changing the lower-level dispatch. If task acceptance were modeled, a binary
acceptance variable $z_m$ and revenue term $-\Gamma_m z_m$ would enter the same
lower-level objective together with $E_m^{\mathrm{req}}z_m$ in the service
constraint.

\subsection{Local approximation and adaptive pricing}

To reduce the number of sensitivity calculations, we form a local
approximation at a reference schedule $j$. Let $u=P^{\mathrm{ch}}-
P^{\mathrm{dis}}$ and $q=Q^{\mathrm{sup}}$. For each period, the
approximation is
\begin{equation}
\widehat\lambda_{t,j}=\lambda^{\max}_{t,j}+
\sum_p\left[g^P_{p,t,j}(u_{p,t}-u_{p,t,j})
+g^Q_{p,t,j}(q_{p,t}-q_{p,t,j})\right].
\end{equation}
The slopes $g^P$ and $g^Q$ are forward differences for charging and
reactive support. Applying the charging slope to net demand approximates
the discharge response because only charging adds reactive demand.
The one-cut procedure uses the energy-only schedule as its reference.
The adaptive procedure uses $\min_j\widehat\lambda_{t,j}$ and the slopes
of the minimizing cut at each time. This envelope can still overestimate
the nonlinear margin.

The adaptive procedure runs four updates, adds a second cut at a selected
schedule, and runs four more updates. At both selection steps, the operator
objective ranks candidates satisfying both the affine and nonlinear tests.
If none pass both tests, the procedure minimizes the objective among
affine-feasible schedules, falling back to the largest nonlinear minimum
margin when none pass the affine test. Thus nonlinear checks enter selection.
The reported pricing counts exclude these checks.

The seven-update one-cut and eight-update adaptive procedures use respective
multiplier steps of 120 and 180, previous-price weights of 0.55 and 0.50,
and reserve factors of 0.45 and 0.60. The results compare these configurations
as a whole. They do not isolate the effect of adding a cut.

\section{Benchmark Design}

The five-bus benchmark covers six hourly intervals and has four vertiports, two electrically weak but energy-cheap
locations and two stronger alternatives. Delivery tasks represent city medical
delivery, logistics turnaround, tourism loops, evening returns, and emergency
edge dispatch. Each task has payload, service revenue, flight energy, safety
reserve, time window, and candidate recharge vertiports. The VSM threshold is
$\rho^{\mathrm{VSM}}=1.08$. The experiments compare energy-only charging, VSM
active-price response without actual reactive-support payment, and full
VSM-aware DLMP with reactive-support and headroom-reserve compensation.

The second benchmark uses the 33-bus feeder of Baran and Wu~\cite{baran1989distribution}
from \texttt{pandapower} with a margin target of 0.72. The feeder loads
are normalized by the network base power. The synthetic aircraft schedules
enter the power flow directly on that same scale. We therefore report
33-bus energy and integrated reactive support in per-unit hours (p.u.$\cdot$h).
For example, a transfer of 0.31 p.u.$\cdot$h corresponds to 3.1 MWh on a 10 MVA
base. In the compact case we use a 1 MVA base. Throughout the tables,
$Q$ denotes delivered reactive support and $R$ denotes reserved headroom.

We use three levels of evaluation. An anchor screen reuses information
from reference cases. A selected-dispatch check evaluates the final schedule
with the nonlinear loadability screen. A full FD run also recomputes
sensitivities throughout the price iterations. We report these separately
because an approximation can change both prices and the schedule selected
by the fleet. The reference margin in each comparison is a numerical
estimate subject to the stopping rules above.

\section{Numerical Results}

\subsection{Core market outcome}

Table~\ref{tab:vsm_market_policy_summary} reports the main benchmark. Energy-only
charging has a minimum loadability margin of 0.9146, below the required 1.08
threshold. Combining the active price with reserve compensation shifts
charging to stronger locations and raises the margin to 1.1185. Adding the full
reactive-support payment raises the minimum margin to 1.1577 and procures 0.47
MVArh of actual reactive support together with 1.5016 MVArh of reserved
inverter headroom.

\begin{table}[H]
\centering
\caption{Core VSM market benchmark.}
\label{tab:vsm_market_policy_summary}
\tablepanel{%
\begin{tabular}{lrrrrrlr}
\toprule
Policy & Min VSM & Weak ch. & Strong ch. & Q sup. & R head. & Feas. & Obj. \\
\midrule
energy & 0.9146 & 2.9400 & 0.5400 & 0.0000 & 0.0000 & no & 90.9917 \\
P+R price & 1.1185 & 2.3586 & 1.1214 & 0.0000 & 1.5900 & yes & 99.6975 \\
P+Q/R & 1.1577 & 2.3586 & 1.1214 & 0.4700 & 1.5016 & yes & 98.7909 \\
\bottomrule
\end{tabular}%
}
\end{table}

Table~\ref{tab:bilevel_decomposition_summary} decomposes the response into
layers. The first layer is energy-only service. The second layer uses the
flight-aware route and timing feasible set together with headroom reserve, which
already restores the base VSM target. The full layer adds actual reactive
support while serving the same delivery-task demand.

\begin{table}[H]
\centering
\caption{Bilevel response decomposition from aircraft spatiotemporal flexibility to Q/R service.}
\label{tab:bilevel_decomposition_summary}
\tablepanel{%
\begin{tabular}{lrrrrrrll}
\toprule
Response & Min VSM & Gain & Weak red. & Q sup. & R head. & Svc util. & Feas. & Served all \\
\midrule
energy & 0.9146 & 0.0000 & 0.0000 & 0.0000 & 0.0000 & 0.0000 & no & yes \\
route+R & 1.1185 & 0.2038 & 0.5814 & 0.0000 & 1.5900 & 0.1617 & yes & yes \\
route+Q/R & 1.1577 & 0.2430 & 0.5814 & 0.4700 & 1.5016 & 0.2005 & yes & yes \\
\bottomrule
\end{tabular}%
}
\end{table}

Table~\ref{tab:component_ablation_summary} gives a stricter component ablation.
The fixed-resource Q/R row shows that local inverter support can restore the
margin but cannot move weak-location charging. With flight-aware routing,
active VSM prices alone transfer 0.5000 MWh from weak to strong vertiports and
raise the margin from 0.9146 to 1.0238, but this still misses the 1.08 target.
Q-only compensation reaches 1.0743 and also misses the target. Adding headroom
reserve to the active-price response restores the target without actual Q,
while Q/R without active relocation restores the target without reducing weak
charging. The full response combines the two mechanisms: 0.5814 MWh of weak
charging reduction together with 0.4700 MVArh of actual Q and 1.5016 MVArh of
reserve. The active-only comparison on the 33-bus feeder isolates the effect of mobility.

\begin{table}[H]
\centering
\caption{Mechanism component ablation for mobility, active VSM price, Q support, and reserve.}
\label{tab:component_ablation_summary}
\tablepanel{%
\begin{tabular}{rllllrl}
\toprule
Row & Case & P price & Q pay & R pay & Min VSM & Feas. \\
\midrule
1 & fixed energy & no & no & no & 0.8277 & no \\
2 & fixed Q/R & yes & yes & yes & 1.1593 & yes \\
3 & flight energy & no & no & no & 0.9146 & no \\
4 & active only & yes & no & no & 1.0238 & no \\
5 & active+R & yes & no & yes & 1.1185 & yes \\
6 & Q only & no & yes & no & 1.0743 & no \\
7 & Q/R no active & no & yes & yes & 1.1301 & yes \\
8 & full flight Q/R & yes & yes & yes & 1.1577 & yes \\
\bottomrule
\end{tabular}%
}
\vspace{4pt}
\tablepanel{%
\begin{tabular}{rrrrrrl}
\toprule
Row & Gain & Weak red. & \shortstack{Strong\\inc.} & Q sup. & R head. & Served all \\
\midrule
1 & 0.0000 & 0.0000 & 0.0000 & 0.0000 & 0.0000 & yes \\
2 & 0.3316 & 0.0000 & 0.0000 & 0.1800 & 1.0116 & yes \\
3 & 0.0000 & 0.0000 & 0.0000 & 0.0000 & 0.0000 & yes \\
4 & 0.1092 & 0.5000 & 0.5000 & 0.0000 & 0.0000 & yes \\
5 & 0.2038 & 0.5814 & 0.5814 & 0.0000 & 1.5900 & yes \\
6 & 0.1597 & 0.0364 & 0.0364 & 0.8568 & 0.0000 & yes \\
7 & 0.2154 & 0.0000 & 0.0000 & 0.5196 & 1.1936 & yes \\
8 & 0.2430 & 0.5814 & 0.5814 & 0.4700 & 1.5016 & yes \\
\bottomrule
\end{tabular}%
}
\end{table}

\subsection{Mission service and inverter headroom}

The benchmark charging requirements are generated from five delivery tasks
rather than exogenous fixed loads. The tasks carry 405 kg of total payload, earn
745 monetary units of service revenue, and require 2.37 MWh of flight energy
plus 1.11 MWh of safety reserve, giving 3.48 MWh of replenishment demand.
Table~\ref{tab:mission_task_detail} reports the task data used to generate this
demand. Table~\ref{tab:mission_headroom_summary} verifies that the VSM-aware
policy serves all task energy while reserving inverter capacity for voltage
support. The VSM-aware dispatch uses 0.47 MVArh of actual reactive support and
1.5016 MVArh of headroom reserve while remaining within the inverter-headroom
constraint. Thus the stability response is not obtained by ignoring delivery
service; it is produced by reallocating charging, procuring realized reactive
support, and reserving converter capacity.

\begin{table}[H]
\centering
\caption{Delivery-task data used to generate aircraft replenishment demand.}
\label{tab:mission_task_detail}
\tablepanel{%
\begin{tabular}{rlllrrr}
\toprule
Row & Task & Origin & Dest. & Release & Deadline & Payload kg \\
\midrule
1 & medical & DowntownHub & AirportWest & 0 & 2 & 85.0000 \\
2 & logistics & RiverLogistics & AirportWest & 1 & 3 & 110.0000 \\
3 & tourism & ScenicPark & ScenicPark & 2 & 4 & 70.0000 \\
4 & return & AirportWest & DowntownHub & 3 & 5 & 95.0000 \\
5 & emergency & RiverLogistics & ScenicPark & 3 & 5 & 45.0000 \\
\bottomrule
\end{tabular}%
}
\vspace{4pt}
\tablepanel{%
\begin{tabular}{rrrrrll}
\toprule
Row & E fly & E res. & E req. & Revenue & \shortstack{Candidate\\ports} & \shortstack{Reroute\\cost} \\
\midrule
1 & 0.6400 & 0.2800 & 0.9200 & 185.0000 & DowntownHub;AirportWest;RiverLogistics & 0.0;13.0;24.0 \\
2 & 0.5200 & 0.2600 & 0.7800 & 152.0000 & RiverLogistics;AirportWest;ScenicPark & 0.0;9.0;18.0 \\
3 & 0.3400 & 0.1600 & 0.5000 & 98.0000 & ScenicPark;AirportWest;RiverLogistics & 0.0;7.0;18.0 \\
4 & 0.6000 & 0.2600 & 0.8600 & 170.0000 & DowntownHub;AirportWest;RiverLogistics & 0.0;12.0;22.0 \\
5 & 0.2700 & 0.1500 & 0.4200 & 140.0000 & RiverLogistics;AirportWest;ScenicPark & 0.0;8.0;12.0 \\
\bottomrule
\end{tabular}%
}
\end{table}
\begin{table}[H]
\centering
\caption{Delivery-task service and inverter-headroom audit.}
\label{tab:mission_headroom_summary}
\tablepanel{%
\begin{tabular}{lrrrrrrrrl}
\toprule
Policy & Min VSM & Served & Q sup. & R head. & Q headroom & Q util. & Svc util. & Min rem. & Served all \\
\midrule
energy & 0.9146 & 3.4800 & 0.0000 & 0.0000 & 9.8332 & 0.0000 & 0.0000 & 0.0906 & yes \\
P+Q/R & 1.1577 & 3.4800 & 0.4700 & 1.5016 & 9.8332 & 0.0478 & 0.2005 & 0.0000 & yes \\
\bottomrule
\end{tabular}%
}
\end{table}

Table~\ref{tab:mission_allocation_feasibility_summary} adds a
candidate-port allocation feasibility audit for the actual lower-level
allocation rows. Both energy-only and VSM-aware policies allocate all
3.48 MWh within each task's candidate recharge ports and release/deadline
window: outside-candidate and outside-window energy are both 0 MWh, and the
maximum demand-balance residual is $1.11\times10^{-16}$ MWh. The VSM-aware
dispatch uses the route alternatives more strongly, increasing nonzero-reroute
allocation from 0.0400 to 0.6214 MWh while still serving every task. This audit
checks continuous fleet-flow task feasibility; it is not an aircraft-level
integer routing certificate.

\begin{table}[H]
\centering
\caption{Task-window and candidate-port allocation feasibility audit.}
\label{tab:mission_allocation_feasibility_summary}
\tablepanel{%
\begin{tabular}{rlrrrrr}
\toprule
Row & Policy & Tasks & \shortstack{Alloc.\\rows} & Demand & Allocated & Max bal. \\
\midrule
1 & energy & 5 & 9 & 3.4800 & 3.4800 & 0.0000 \\
2 & P+Q/R & 5 & 9 & 3.4800 & 3.4800 & 0.0000 \\
\bottomrule
\end{tabular}%
}
\vspace{4pt}
\tablepanel{%
\begin{tabular}{rrrrrll}
\toprule
Row & \shortstack{Outside\\cand.} & \shortstack{Outside\\window} & \shortstack{Reroute\\MWh} & \shortstack{Reroute\\cost} & \shortstack{Alloc.\\feas.} & Served all \\
\midrule
1 & 0.0000 & 0.0000 & 0.0400 & 0.4800 & yes & yes \\
2 & 0.0000 & 0.0000 & 0.6214 & 7.4568 & yes & yes \\
\bottomrule
\end{tabular}%
}
\end{table}

Table~\ref{tab:mission_single_port_assignment_summary} adds a single-port
task-assignment audit that enumerates one recharge-port choice per delivery
task under the same fixed energy-only and VSM-aware prices. Out of 243
candidate assignments per policy, 233 are feasible. The best VSM-aware
single-port assignment still reaches $\lambda^{\max}=1.1577$ against the
1.0800 threshold, serves every task, and increases nonzero-reroute allocation
to 0.8600 MWh, with only a 0.3389\% objective gap relative to the continuous
fleet-flow response. This diagnostic narrows the continuous-flow concern, but
it remains a single-port assignment audit rather than an aircraft-level integer
routing certificate.

\begin{table}[H]
\centering
\caption{Single-port assignment at fixed prices. The objective gap is relative to the continuous response under the same prices.}
\label{tab:mission_single_port_assignment_summary}
\tablepanel{%
\begin{tabular}{lrrrrrrr}
\toprule
Policy & Feasible & Min VSM & \shortstack{Reroute\\(MWh)} & Q (MVArh) & R (MVArh) & Objective & Gap (\%) \\
\midrule
Energy only & 233/243 & 0.8277 & 0.0000 & 0.0000 & 0.0000 & 91.0717 & 0.0879 \\
VSM-aware & 233/243 & 1.1577 & 0.8600 & 0.6000 & 1.4372 & 99.1258 & 0.3389 \\
\bottomrule
\end{tabular}%
}
\end{table}

Table~\ref{tab:operator_physical_feasibility_summary} reports an operator
physical-feasibility audit for four representative lower-level dispatches:
compact energy-only, compact VSM-aware, IEEE energy-only, and IEEE scarcity
dispatch. The audit directly checks demand balance, charging/discharging
limits, reactive and reserve limits, inverter headroom, safety-discharge
budgets, and nonnegativity. The largest demand residual is
$1.11\times10^{-16}$ MWh and the largest capacity residual is
$1.11\times10^{-16}$, while the IEEE scarcity dispatch uses 0.3920 MVArh of Q
and 0.1720 MVArh of headroom reserve without violating physical limits. This
is an operator dispatch physical constraints audit, not a market-equilibrium
or global-optimality certificate.

\begin{table}[H]
\centering
\caption{Operator-dispatch physical feasibility audit.}
\label{tab:operator_physical_feasibility_summary}
\tablepanel{%
\begin{tabular}{lllrrrrrrl}
\toprule
Case & Feeder & Solved & \shortstack{Max demand\\bal.} & \shortstack{Max cap.\\viol.} & Min rem. & \shortstack{Max inv.\\util.} & Q sup. & R head. & Served all \\
\midrule
compact energy & compact synthetic & yes & 0.0000 & 0.0000 & 0.0906 & 0.8510 & 0.0000 & 0.0000 & yes \\
compact VSM & compact synthetic & yes & 0.0000 & 0.0000 & -0.0000 & 1.0000 & 0.4700 & 1.5016 & yes \\
ieee33 energy only & ieee33 & yes & 0.0000 & 0.0000 & 0.0187 & 0.8101 & 0.0000 & 0.0000 & yes \\
\shortstack{ieee33 scarcity\\dispatch} & ieee33 & yes & 0.0000 & 0.0000 & 0.0000 & 1.0000 & 0.3920 & 0.1720 & yes \\
\bottomrule
\end{tabular}%
}
\end{table}

Table~\ref{tab:service_availability_summary} further audits whether procured
Q/R service is colocated in time with aircraft charging or discharge activity.
In the core VSM-market run, all 1.9716 MVArh of Q/R service occurs at
port-time points with same-period aircraft activity. In the fleet-scale runs,
all nonzero-service cases have at least 93.43\% of Q/R service colocated with
same-period activity, and the low $0.70\times$ fleet case procures no service
because energy-only charging is already VSM feasible. This audit is distinct
from the network-size screen, which is used later only as a controlled
scarcity-signal mechanism screen with station-level Q/R opportunity.

\begin{table}[H]
\centering
\caption{Q/R service availability audit for main and fleet-scale VSM-market runs.}
\label{tab:service_availability_summary}
\tablepanel{%
\begin{tabular}{lrrrrr}
\toprule
Case & Q/R svc. & \shortstack{Active\\share} & Idle svc. & Active p-t & Idle p-t \\
\midrule
core market & 1.9716 & 1.0000 & 0.0000 & 9 & 0 \\
fleet 0.70x & 0.0000 & 1.0000 & 0.0000 & 0 & 0 \\
fleet 0.85x & 0.4536 & 1.0000 & 0.0000 & 3 & 0 \\
fleet 1.00x & 1.9716 & 1.0000 & 0.0000 & 9 & 0 \\
fleet 1.10x & 1.9930 & 1.0000 & 0.0000 & 10 & 0 \\
fleet 1.20x & 2.4652 & 0.9351 & 0.1600 & 11 & 1 \\
fleet 1.30x & 2.4368 & 0.9343 & 0.1600 & 11 & 1 \\
fleet 1.40x & 2.5828 & 0.9574 & 0.1100 & 12 & 1 \\
\bottomrule
\end{tabular}%
}
\end{table}

\subsection{Reactive headroom sensitivity}

Table~\ref{tab:headroom_sensitivity_summary} varies the aircraft charger
reactive capability and the corresponding inverter headroom while keeping the
same delivery-task demand. With no reactive headroom, the operator can still
meet the base VSM threshold through charging relocation, but the margin
$\lambda^{\max}=1.0996$ does not satisfy the robust service grade of 1.15 and
no reactive or reserve service is available. At 25\% of the baseline reactive
capability, the market procures 0.1175 MVArh of actual reactive support and
0.3975 MVArh of reserve, improving the margin to 1.1479 but still missing the
robust target. At 50\% capability, the market reaches the robust service grade.
Increasing headroom further allows more Q/R service and lowers the operator's
private price-response objective. This sensitivity supports the modeling choice
that voltage-stability support requires explicit converter headroom rather than
unlimited free reactive power.

\begin{table}[H]
\centering
\caption{Sensitivity to reactive power capability and inverter headroom.}
\label{tab:headroom_sensitivity_summary}
\tablepanel{%
\begin{tabular}{rrlrrrrr}
\toprule
Q scale & Min VSM & \shortstack{Robust\\feas.} & No-Q VSM & Q sup. & R head. & Weak ch. & Obj. \\
\midrule
0.0000 & 1.0996 & no & 1.0996 & 0.0000 & 0.0000 & 2.3950 & 102.0343 \\
0.2500 & 1.1479 & no & 1.1044 & 0.1175 & 0.3975 & 2.3859 & 101.0843 \\
0.5000 & 1.1577 & yes & 1.1091 & 0.2350 & 0.7950 & 2.3768 & 100.2091 \\
1.0000 & 1.1577 & yes & 1.1185 & 0.4700 & 1.5016 & 2.3586 & 98.7909 \\
1.5000 & 1.1577 & yes & 1.1278 & 0.7050 & 2.1652 & 2.3404 & 97.4766 \\
\bottomrule
\end{tabular}%
}
\end{table}

\subsection{Task uncertainty and reserve activation}

The headroom-reserve product is intended to create real-time voltage-stability
availability, not only a lower-level bookkeeping variable. To audit this point,
Table~\ref{tab:uncertainty_reserve_summary} evaluates the nominal VSM-DLMP
prices on six out-of-sample task and load perturbations, including delayed
replenishment windows, weak-port replenishment surges, and evening emergency
delay. The no-reserve response is feasible in three of six scenarios. The same
VSM price with scheduled reserve also serves every perturbed delivery demand,
but the reserve has not yet been activated. When the DSO activates the reserved
headroom as additional reactive support, the number of feasible scenarios rises
to four of six, the worst-case margin increases from 0.9121 to 1.0221, and the
critical off-peak delay cluster recovers from 0.9786 to 1.0964. The activated
reserve remains within the inverter-headroom constraint. This test supports
the economic role of the reserve payment: it purchases a recourse option for
task-timing deviations that cannot be captured by scheduled Q alone.

\begin{table}[H]
\centering
\caption{Out-of-sample task-uncertainty stress test for headroom-reserve activation.}
\label{tab:uncertainty_reserve_summary}
\tablepanel{%
\begin{tabular}{lrrrrrrrrr}
\toprule
Policy & Scen. & \shortstack{Feas.\\scen.} & Worst VSM & Mean VSM & \shortstack{Gain vs\\no-R} & Max short. & Act. R & Mean R & \shortstack{Served\\share} \\
\midrule
no reserve & 6 & 3 & 0.9121 & 1.0433 & 0.0000 & 0.1679 & 0.0000 & 0.0000 & 1.0000 \\
reserve scheduled & 6 & 3 & 0.9121 & 1.0426 & -0.0008 & 0.1679 & 0.0000 & 1.5231 & 1.0000 \\
reserve activated & 6 & 4 & 1.0221 & 1.0993 & 0.0559 & 0.0579 & 6.0092 & 1.5231 & 1.0000 \\
\bottomrule
\end{tabular}%
}
\end{table}

\subsection{Seeded stochastic task sampling}

Table~\ref{tab:stochastic_task_sampling_summary} extends the hand-built
uncertainty cases with 20 seeded task-arrival samples. Each sample perturbs the
base loading level, total replenishment scale, weak-port replenishment bias,
and task-window delays while keeping all delivery replenishment requirements
served. The no-reserve policy is feasible in 6 of 20 samples. Scheduling
reserve without activation is intentionally not counted as current reactive
support; it has only a small mean VSM gain because the reserved headroom is a
future option. When that reserve is activated as recourse reactive support, the
feasible sample count rises to 8, the worst-case VSM improves from 0.7261 to
0.8110, and the 10th-percentile VSM improves from 0.7816 to 0.8742. This
sampled audit reduces the risk that the reserve value is an artifact of a
single manually constructed delay cluster.

\begin{table}[H]
\centering
\caption{Seeded stochastic task-arrival and replenishment sampling for reserve activation.}
\label{tab:stochastic_task_sampling_summary}
\tablepanel{%
\begin{tabular}{rlrrrrr}
\toprule
Row & Policy & Scen. & \shortstack{Feas.\\scen.} & Recovered & Worst VSM & P10 VSM \\
\midrule
1 & no reserve & 20 & 6 & 0 & 0.7261 & 0.7816 \\
2 & reserve scheduled & 20 & 7 & 1 & 0.7261 & 0.7816 \\
3 & reserve activated & 20 & 8 & 2 & 0.8110 & 0.8742 \\
\bottomrule
\end{tabular}%
}
\vspace{4pt}
\tablepanel{%
\begin{tabular}{rrrrrr}
\toprule
Row & Med. VSM & \shortstack{Gain vs\\no-R} & Act. R & Mean R & \shortstack{Served\\share} \\
\midrule
1 & 1.0302 & 0.0000 & 0.0000 & 0.0000 & 1.0000 \\
2 & 1.0547 & 0.0025 & 0.0000 & 1.4856 & 1.0000 \\
3 & 1.0547 & 0.0547 & 20.3359 & 1.4856 & 1.0000 \\
\bottomrule
\end{tabular}%
}
\end{table}

\subsection{Candidate-set oracle audit}

The price-response mechanism is not claimed to solve the centralized nonconvex
VSM-constrained dispatch problem globally. To quantify the efficiency loss, we
screen a grid of price-update penalties and damping factors and select
candidate-set oracles under two service grades. The base oracle enforces only
the paper's minimum VSM target $\rho^{\mathrm{VSM}}=1.08$, whereas the robust
oracle enforces a higher service target of 1.15 to represent forecast error and
operating reserve. Table~\ref{tab:centralized_oracle_summary} shows that the
minimum-cost base and robust candidate oracles coincide in this benchmark after
the headroom-reserve product is introduced: both reach
$\lambda^{\max}=1.1593$ with 0.18 MVArh of actual reactive support and 0.6262
MVArh of headroom reserve. The default VSM-aware market reaches
$\lambda^{\max}=1.1577$, remains robust-service feasible, and is 3.84\% above
the robust candidate-oracle physical cost while inducing more weak-location
charging reduction and larger Q/R service procurement. This audit clarifies
that the proposed bilevel mechanism is a decentralized service-procurement
heuristic with measured candidate-set efficiency, not an asserted global
optimizer.

\begin{table}[H]
\centering
\caption{Candidate-set oracle audit for VSM service grades.}
\label{tab:centralized_oracle_summary}
\tablepanel{%
\begin{tabular}{lrllrlrrr}
\toprule
Policy & Min VSM & Base feas. & \shortstack{Robust\\feas.} & Phys. cost & \shortstack{Gap robust\\\%} & Weak ch. & Q sup. & R head. \\
\midrule
energy & 0.9146 & no & no & 90.9917 & -- & 2.9400 & 0.0000 & 0.0000 \\
base candidate oracle & 1.1593 & yes & yes & 96.2323 & 0.0000 & 2.9400 & 0.1800 & 0.6262 \\
\shortstack{robust candidate\\oracle} & 1.1593 & yes & yes & 96.2323 & 0.0000 & 2.9400 & 0.1800 & 0.6262 \\
P+Q/R & 1.1577 & yes & yes & 99.9245 & 3.8368 & 2.3586 & 0.4700 & 1.5016 \\
\bottomrule
\end{tabular}%
}
\end{table}

The lower-level aircraft operator LP was also audited directly under four
representative compact and IEEE 33-bus price signals: energy-only, VSM-aware
DLMP, IEEE scarcity, and the saved full-FD IEEE market prices. The
lower-level operator LP KKT audit in
Table~\ref{tab:operator_kkt_summary} reconstructs the LP matrices independently
of the response wrapper and checks HiGHS primal, stationarity, and
complementarity residuals. The largest equality or inequality residual is
$1.11\times 10^{-16}$, the largest stationarity residual is
$7.11\times 10^{-15}$; in the generated CSV audit these appear as 1.11e-16 and
7.11e-15. Complementarity is zero, and all delivery demands are served. This is
a numerical optimality certificate for the continuous
lower-level fleet-flow LP under the tested price signals, not a
market-equilibrium proof for the upper-level price-response process.

\begin{table}[H]
\centering
\caption{Lower-level aircraft-operator LP KKT audit.}
\label{tab:operator_kkt_summary}
\tablepanel{%
\begin{tabular}{rllrrrr}
\toprule
Row & Case & Feeder & objective & Eq. resid. & \shortstack{Ineq.\\viol.} & \shortstack{Stat.\\resid.} \\
\midrule
1 & compact energy & compact synthetic & 90.9917 & 0.0000 & 0.0000 & 0.0000 \\
2 & compact VSM & compact synthetic & 98.7909 & 0.0000 & 0.0000 & 0.0000 \\
3 & IEEE scarcity & ieee33 & 4.4874 & 0.0000 & 0.0000 & 0.0000 \\
4 & IEEE full-FD & ieee33 & 11.0050 & 0.0000 & 0.0000 & 0.0000 \\
\bottomrule
\end{tabular}%
}
\vspace{4pt}
\tablepanel{%
\begin{tabular}{rrrrrl}
\toprule
Row & \shortstack{Comp.\\resid.} & Served & Q sup. & R head. & Served all \\
\midrule
1 & 0.0000 & 3.4800 & 0.0000 & 0.0000 & yes \\
2 & 0.0000 & 3.4800 & 0.4700 & 1.5016 & yes \\
3 & 0.0000 & 0.5300 & 0.3920 & 0.1720 & yes \\
4 & 0.0000 & 0.5300 & 0.0545 & 0.0980 & yes \\
\bottomrule
\end{tabular}%
}
\end{table}

\begin{figure}[H]
\centering
\includegraphics[width=0.98\linewidth]{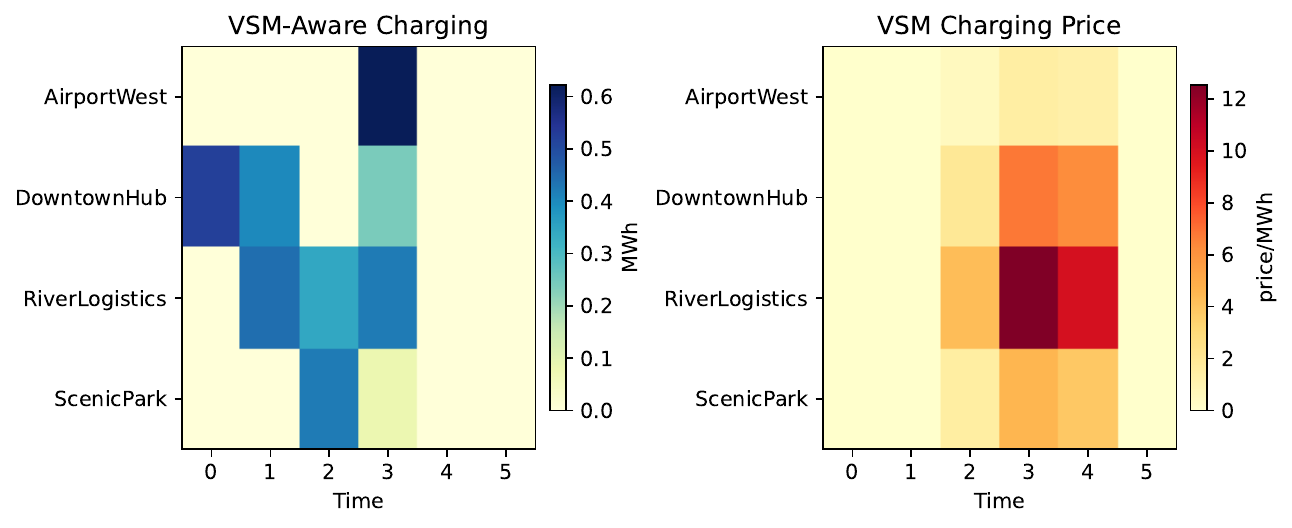}
\caption{VSM-aware charging schedule and VSM charging price.}
\label{fig:price_dispatch}
\end{figure}

Figure~\ref{fig:price_dispatch} shows the resulting VSM-aware charging schedule
and VSM price surface. The largest scarcity prices occur at electrically weak
and temporally stressed locations, inducing the aircraft operator to use
stronger alternatives where flight-feasible.

Table~\ref{tab:price_signal_summary} audits the price signal at the energy-only
operating point. Weak vertiports have substantially more negative
$\partial \lambda^{\max}/\partial P^{\mathrm{ch}}$ and larger positive
$\partial \lambda^{\max}/\partial Q^{\mathrm{sup}}$ than strong alternatives,
which explains why the VSM charge and reactive payment concentrate at weak
locations during binding periods.

\begin{table}[H]
\centering
\caption{CPF marginal price-signal audit.}
\label{tab:price_signal_summary}
\tablepanel{%
\begin{tabular}{rrrrrrr}
\toprule
Bind t & \shortstack{Weak\\dlam/dP} & \shortstack{Strong\\dlam/dP} & \shortstack{Weak\\dlam/dQ} & \shortstack{Strong\\dlam/dQ} & Weak price & \shortstack{Strong\\price} \\
\midrule
3 & -1.0506 & -0.2372 & 0.7378 & 0.1478 & 9.6506 & 2.9687 \\
\bottomrule
\end{tabular}%
}
\end{table}

\subsection{Voltage constraint versus loadability margin}

\begin{figure}[H]
\centering
\includegraphics[width=0.92\linewidth]{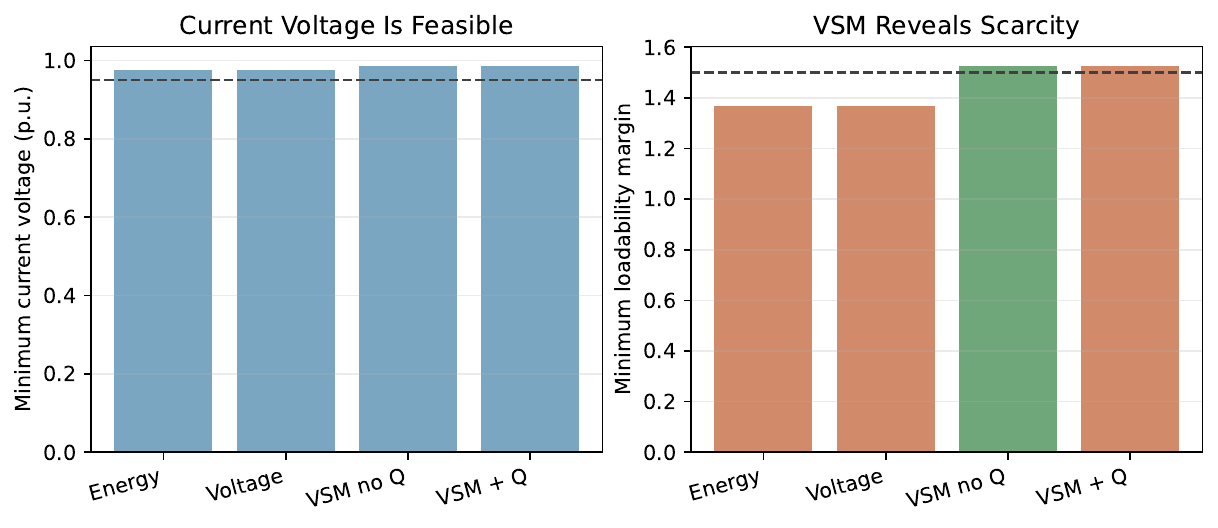}
\caption{A case where current voltage is feasible but P--V loadability margin is scarce.}
\label{fig:voltage_vsm}
\end{figure}

Table~\ref{tab:voltage_vsm_distinction} and Fig.~\ref{fig:voltage_vsm}
isolate the difference between a pointwise voltage constraint and a P--V
loadability-margin constraint. In this case, energy-only charging has a minimum
current voltage of 0.9750 p.u., so a conventional $V_i\ge 0.95$ constraint is
silent. A voltage-only DLMP baseline, constructed from current-voltage
sensitivity rather than CPF loadability sensitivity, therefore produces the same
operating point and remains VSM scarce. Nevertheless, the minimum loadability
margin is only 1.3694, below the required 1.5 target. The VSM-aware price
restores the margin to 1.5261 through headroom reserve and actual reactive
support, while the voltage-only price remains inactive. In the reserve-only VSM
response, 0.6160 MVArh of headroom reserve is sufficient to meet the target; in
the full VSM-aware response, the operator additionally provides 0.18 MVArh of
actual reactive support. This case demonstrates that VSM coordination is not
merely a surrogate for current-voltage regulation.

\begin{table}[H]
\centering
\caption{Voltage-feasible but VSM-scarce operating case.}
\label{tab:voltage_vsm_distinction}
\tablepanel{%
\begin{tabular}{lrlrrlrrr}
\toprule
Policy & Min V0 & V feas. & Min VSM & VSM th. & Feas. & Weak ch. & Q sup. & R head. \\
\midrule
energy & 0.9750 & yes & 1.3694 & 1.5000 & no & 2.6820 & 0.0000 & 0.0000 \\
voltage only dlmp & 0.9750 & yes & 1.3694 & 1.5000 & no & 2.6820 & 0.0000 & 0.0000 \\
P+R price & 0.9864 & yes & 1.5261 & 1.5000 & yes & 2.6820 & 0.0000 & 0.6160 \\
P+Q/R & 0.9864 & yes & 1.5261 & 1.5000 & yes & 2.6820 & 0.1800 & 0.6160 \\
\bottomrule
\end{tabular}%
}
\end{table}

Table~\ref{tab:voltage_only_trace_summary} exposes the iteration-level reason
for this difference. Across all six voltage-only DLMP iterations, the maximum
current-voltage violation is zero, the associated scarcity multiplier is zero,
and the induced active/reactive price signal remains exactly zero; the selected
dispatch therefore stays at VSM 1.3694 and never reaches the 1.5 target. In
contrast, the VSM-DLMP trace activates a scarcity multiplier of 66.2024, a
maximum active charging price of 29.3176, and a maximum reactive payment of
22.3669 before selecting a dispatch with VSM 1.5261.

\begin{table}[H]
\centering
\caption{Voltage-only DLMP iteration trace audit.}
\label{tab:voltage_only_trace_summary}
\tablepanel{%
\begin{tabular}{rlrrrrr}
\toprule
Row & Trace & iterations & Sel. iter. & \shortstack{Max V\\viol.} & Max mu & \shortstack{Max P\\price} \\
\midrule
1 & voltage only & 6 & 0 & 0.0000 & 0.0000 & 0.0000 \\
2 & VSM-DLMP & 7 & 1 & 0.0000 & 66.2024 & 29.3176 \\
\bottomrule
\end{tabular}%
}
\vspace{4pt}
\tablepanel{%
\begin{tabular}{rrrrrll}
\toprule
Row & Max Q pay & First VSM & \shortstack{Selected\\VSM} & VSM th. & \shortstack{Any VSM\\feas.} & \shortstack{Price\\active} \\
\midrule
1 & 0.0000 & 1.3694 & 1.3694 & 1.5000 & no & no \\
2 & 22.3669 & 1.3694 & 1.5261 & 1.5000 & yes & yes \\
\bottomrule
\end{tabular}%
}
\end{table}

\subsection{P--V curve audit}

\begin{figure}[H]
\centering
\includegraphics[width=0.82\linewidth]{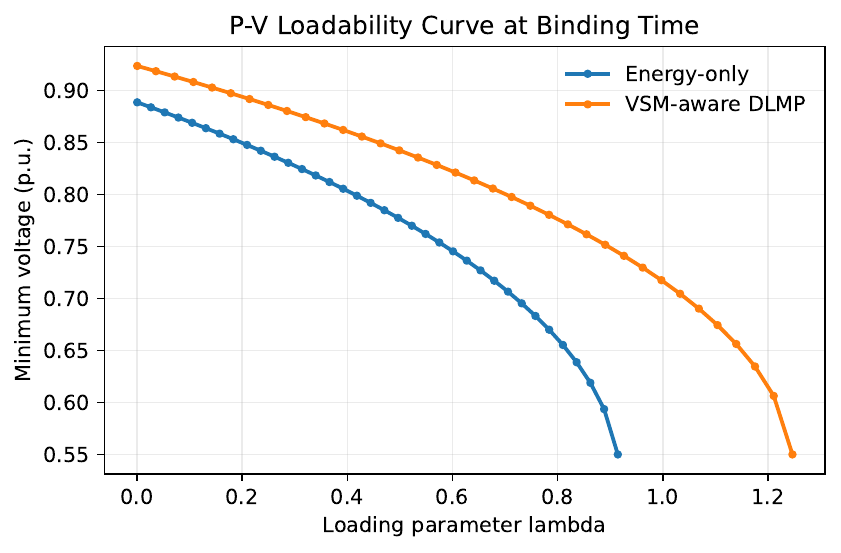}
\caption{P--V loadability curve at the energy-only binding time.}
\label{fig:pv_curve}
\end{figure}

The P--V curve audit in Fig.~\ref{fig:pv_curve} verifies that the scalar margin
change corresponds to a loadability-curve shift. At the energy-only binding
time, the margin rises by 0.2430. Table~\ref{tab:pv_curve_summary} summarizes
the binding-time audit.

\begin{table}[H]
\centering
\caption{P-V curve loadability-margin audit.}
\label{tab:pv_curve_summary}
\tablepanel{%
\begin{tabular}{rrrrrrr}
\toprule
Bind t & Thresh. & \shortstack{Energy\\bind} & \shortstack{stable min\\lambda} & Gain & \shortstack{Energy\\nose} & VSM nose \\
\midrule
3 & 1.0800 & 0.9146 & 1.1577 & 0.2430 & 2 & 2 \\
\bottomrule
\end{tabular}%
}
\end{table}

\subsection{CPF method validation}

Table~\ref{tab:cpf_method_validation} validates the loadability-margin screen
with an independent pseudo-arclength CPF trace. The trace is corrected with the
augmented power-flow and arclength equations, then interpolated at the same
low-voltage boundary used by the margin screen. Across the energy-only binding
time, the VSM-aware dispatch at the same time, and the VSM-aware dispatch at
its own binding time, the maximum absolute discrepancy is below
$2.0\times 10^{-4}$. This supports using the faster bisection screen for the
repeated marginal-price evaluations.

\begin{table}[H]
\centering
\caption{Predictor-corrector CPF validation of the loadability-margin screen.}
\label{tab:cpf_method_validation}
\tablepanel{%
\begin{tabular}{lrrrrrr}
\toprule
Policy & t & \shortstack{Search\\lam.} & \shortstack{PC floor\\lam.} & \shortstack{PC peak\\lam.} & Abs. err. & Trace pts. \\
\midrule
\shortstack{energy only core\\binding} & 3 & 0.9146 & 0.9144 & 0.9189 & 0.0002 & 43 \\
vsm aware same time & 3 & 1.2469 & 1.2468 & 1.2488 & 0.0001 & 52 \\
vsm aware own binding & 1 & 1.1577 & 1.1575 & 1.1590 & 0.0002 & 48 \\
\bottomrule
\end{tabular}%
}
\end{table}

Table~\ref{tab:ieee33_predictor_corrector_summary} extends the same
cross-check to selected IEEE 33-bus binding dispatches. The spot audit includes
the $1.25\times$ energy-only and scarcity-dispatch binding points, the
$1.15\times$ energy-only point, and the saved $1.15\times$ full
finite-difference market dispatch. The maximum discrepancy between the
bisection screen and the predictor-corrector voltage-floor crossing is
$4.8\times 10^{-5}$, including the recovered full-FD dispatch at margin
0.7223. This is a feeder-level predictor-corrector spot validation of selected
dispatches, not a replacement of the repeated market loop by
predictor-corrector CPF.

\begin{table}[H]
\centering
\caption{IEEE 33-bus predictor-corrector spot validation of selected binding dispatches.}
\label{tab:ieee33_predictor_corrector_summary}
\tablepanel{%
\begin{tabular}{lrrrrrrl}
\toprule
Case & Load scale & Bind t & \shortstack{Search\\lam.} & \shortstack{PC floor\\lam.} & Abs. err. & Trace pts. & Feas. \\
\midrule
1.25 energy & 1.2500 & 2 & 0.5427 & 0.5426 & 0.0000 & 75 & no \\
1.25 scarcity & 1.2500 & 1 & 0.6494 & 0.6494 & 0.0000 & 83 & no \\
1.15 energy & 1.1500 & 2 & 0.6113 & 0.6113 & 0.0000 & 78 & no \\
1.15 full-FD & 1.1500 & 1 & 0.7223 & 0.7223 & 0.0000 & 86 & yes \\
\bottomrule
\end{tabular}%
}
\end{table}

\subsection{Affine VSM-cut validation}

Table~\ref{tab:affine_cut_summary} audits a local affine surrogate of the
time-indexed loadability margin. The cut is built at the energy-only dispatch
from the same finite-difference CPF marginals used for VSM pricing, then
evaluated along the path from the energy-only dispatch to the VSM-aware
dispatch. The affine approximation is exact at the base point, preserves the
VSM-feasibility classification along the tested path, tracks the binding time,
and remains conservative but feasible at the final VSM-aware dispatch. This
does not replace CPF globally; it demonstrates that finite-difference VSM
marginals can be converted into local affine cuts, which is a credible path for
reducing repeated CPF calls in larger market iterations.

\begin{table}[H]
\centering
\caption{Local affine VSM-cut validation along the energy-to-VSM-aware dispatch path.}
\label{tab:affine_cut_summary}
\tablepanel{%
\begin{tabular}{rrrrrrll}
\toprule
Path frac. & Ref. VSM & Affine VSM & Min err. & Ref. bind & \shortstack{Affine\\bind} & Ref. feas. & Aff. feas. \\
\midrule
0.0000 & 0.9146 & 0.9146 & 0.0000 & 3 & 3 & no & no \\
0.2500 & 1.0004 & 1.0014 & 0.0010 & 3 & 3 & no & no \\
0.5000 & 1.0919 & 1.0881 & 0.0038 & 3 & 3 & yes & yes \\
0.7500 & 1.1688 & 1.1749 & 0.0061 & 3 & 3 & yes & yes \\
1.0000 & 1.1577 & 1.0834 & 0.0743 & 1 & 1 & yes & yes \\
\bottomrule
\end{tabular}%
}
\end{table}

\subsection{Surrogate-cut market iteration}

The previous subsection validates the local affine cut as a diagnostic. We next
use the same cut inside the market loop. Table~\ref{tab:surrogate_cut_summary}
compares three outcomes: energy-only charging, the full finite-difference
VSM-price market, and a surrogate-cut market that builds one energy-point VSM
cut and reuses it for all price updates. The surrogate-cut market restores the
nonlinear CPF margin to the same value as the full market in this benchmark, serves
all delivery-task energy, shifts weak-location charging, and procures Q/R
service. Its pricing loop uses one CPF marginal pass rather than seven,
reducing marginal-pricing CPF evaluations from 378 to 54. The nonlinear screen checks the resulting dispatch.

\begin{table}[H]
\centering
\caption{Surrogate-cut market compared with full finite-difference VSM pricing.}
\label{tab:surrogate_cut_summary}
\tablepanel{%
\begin{tabular}{rlrllrr}
\toprule
Row & Policy & Ref. VSM & Affine VSM & Feas. & Weak ch. & Q sup. \\
\midrule
1 & energy & 0.9146 & -- & no & 2.9400 & 0.0000 \\
2 & full FD & 1.1577 & -- & yes & 2.3586 & 0.4700 \\
3 & surrogate & 1.1577 & 1.0834 & yes & 2.3200 & 0.6400 \\
\bottomrule
\end{tabular}%
}
\vspace{4pt}
\tablepanel{%
\begin{tabular}{rrrrrr}
\toprule
Row & R head. & Phys. cost & \shortstack{Pricing\\CPF evals} & \shortstack{Marg.\\passes} & \shortstack{Eval red.\\\%} \\
\midrule
1 & 0.0000 & 90.9917 & 0 & 0 & 100.0000 \\
2 & 1.5016 & 99.9245 & 378 & 7 & 0.0000 \\
3 & 1.1534 & 108.6056 & 54 & 1 & 85.7143 \\
\bottomrule
\end{tabular}%
}
\end{table}

\subsection{Mobility value}

Table~\ref{tab:mobility_value_summary} compares a fixed-location resource with
the same inverter capabilities against the flight-flexible aircraft case. The
fixed resource can restore the VSM target through reactive support, but it
cannot shift weak-location charging. The flight-flexible case creates 0.5 MWh of
route-only weak-charge reduction. This distinction is the main reason the
problem is not ordinary V2G.

\begin{table}[H]
\centering
\caption{Fixed-location baseline versus flight-flexible aircraft.}
\label{tab:mobility_value_summary}
\tablepanel{%
\begin{tabular}{lrrrrrr}
\toprule
Baseline & VSM-DLMP & Weak red. & Route red. & Q sup. & R head. & Obj. \\
\midrule
\shortstack{fixed location\\resource} & 1.1593 & 0.0000 & 0.0000 & 0.1800 & 1.0116 & 100.5168 \\
\shortstack{flight flexible\\aircraft} & 1.1577 & 0.5814 & 0.5814 & 0.4700 & 1.5016 & 98.7909 \\
\bottomrule
\end{tabular}%
}
\end{table}

\begin{figure}[H]
\centering
\includegraphics[width=0.78\linewidth]{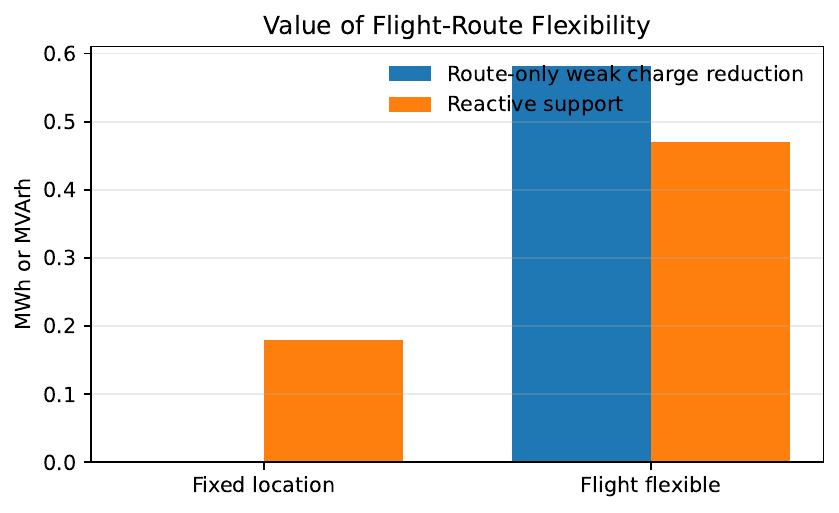}
\caption{Fixed-location baseline versus flight-flexible aircraft.}
\label{fig:mobility}
\end{figure}

\subsection{Route flexibility and stress}

\begin{figure}[H]
\centering
\includegraphics[width=0.9\linewidth]{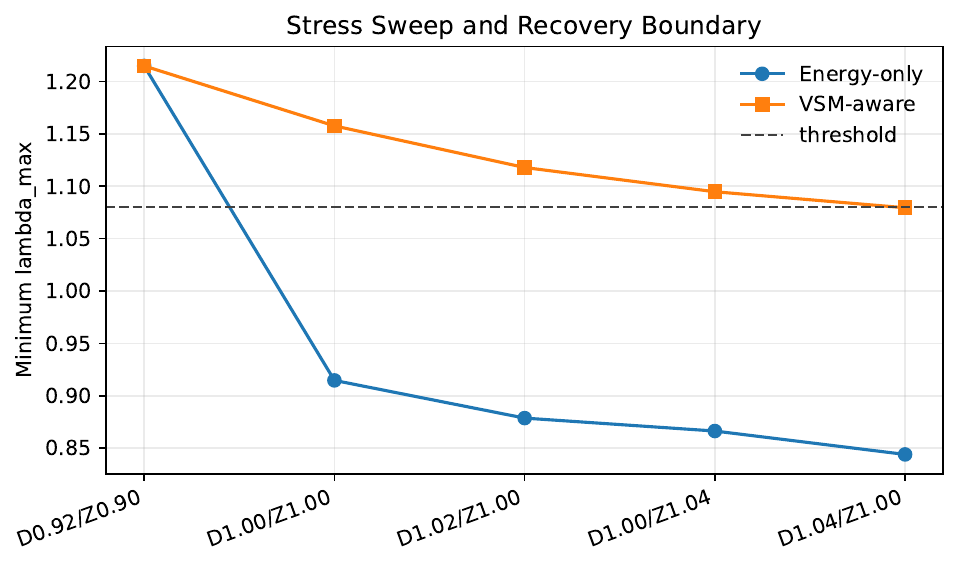}
\caption{Stress sweep and VSM recovery boundary.}
\label{fig:stress}
\end{figure}

The route-flexibility sweep in Table~\ref{tab:route_flexibility_aggregate}
shows that low-flexibility cases rely primarily on inverter support, whereas
medium and high flexibility enable weak-location charging reduction. The stress
sweep in Table~\ref{tab:stress_sweep_aggregate} and Fig.~\ref{fig:stress}
demonstrates the recovery boundary: aircraft flexibility substantially improves
loadability margin across stressed cases, but the heaviest case remains just
below the target. This is a useful operational conclusion: mobile aircraft
charging can buy back voltage-stability margin, but it is not a substitute for
all grid reinforcement.

\begin{table}[H]
\centering
\caption{Effect of route flexibility on VSM response.}
\label{tab:route_flexibility_aggregate}
\tablepanel{%
\begin{tabular}{lrrrrrr}
\toprule
Flex. & Energy VSM & VSM-DLMP & Gain & Weak red. & Q sup. & R head. \\
\midrule
low & 0.8277 & 1.1593 & 0.3316 & 0.0000 & 0.1800 & 1.0116 \\
medium & 0.9146 & 1.1577 & 0.2430 & 0.5814 & 0.4700 & 1.5016 \\
high & 0.8558 & 1.1577 & 0.3018 & 0.3200 & 0.3100 & 1.4852 \\
\bottomrule
\end{tabular}%
}
\end{table}
\begin{table}[H]
\centering
\caption{Stress sweep across demand and weak-feeder impedance.}
\label{tab:stress_sweep_aggregate}
\tablepanel{%
\begin{tabular}{rrrrrl}
\toprule
Load scale & Weak Z & Energy VSM & VSM-DLMP & Gain & Feas. \\
\midrule
0.9200 & 0.9000 & 1.2149 & 1.2149 & 0.0000 & yes \\
1.0000 & 1.0000 & 0.9146 & 1.1577 & 0.2430 & yes \\
1.0200 & 1.0000 & 0.8786 & 1.1179 & 0.2393 & yes \\
1.0000 & 1.0400 & 0.8663 & 1.0948 & 0.2285 & yes \\
1.0400 & 1.0000 & 0.8439 & 1.0795 & 0.2355 & no \\
\bottomrule
\end{tabular}%
}
\end{table}

\subsection{Fleet-scale stress and recovery boundary}

\begin{figure}[H]
\centering
\includegraphics[width=0.86\linewidth]{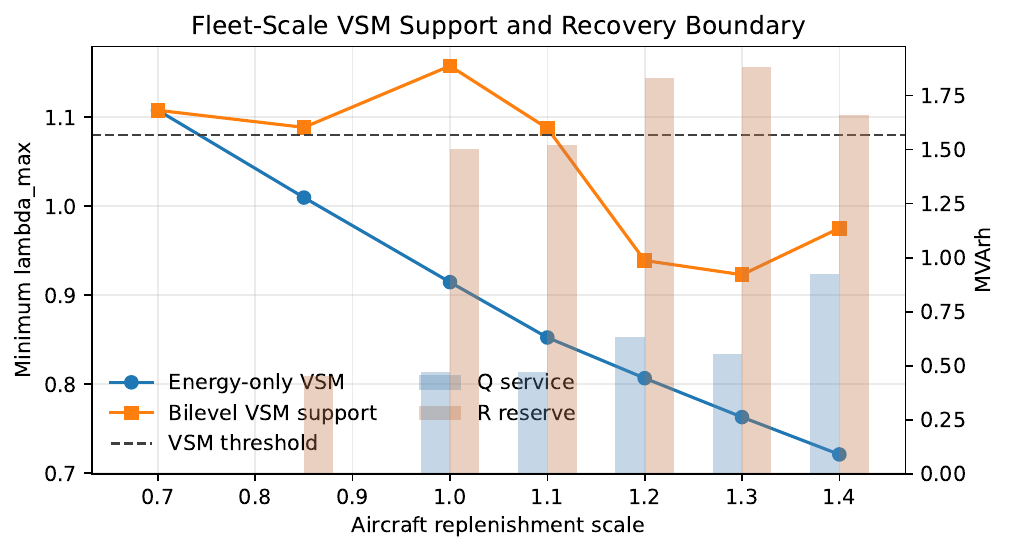}
\caption{Aircraft fleet-scale VSM support and recovery boundary.}
\label{fig:fleet_scale}
\end{figure}

Table~\ref{tab:fleet_scale_summary} and Fig.~\ref{fig:fleet_scale} scale the
aircraft replenishment demand while keeping the same distribution system and
flight-task structure. At low fleet scale, energy-only charging remains VSM
feasible and no stability service is procured. At moderate fleet scales,
energy-only charging becomes VSM scarce, but the bilevel response restores the
target by reallocating charging and procuring headroom reserve and, at nominal
scale and above, actual reactive support. At high fleet scales, the aircraft
resource still provides material margin gains and increasing Q/R service, but
the target is not fully restored. This scale study supports two claims: the
service is activated by aircraft fleet growth, and mobile aircraft flexibility
has a measurable recovery boundary rather than unlimited grid-support capacity.

\begin{table}[H]
\centering
\caption{Aircraft fleet-scale VSM support and recovery boundary.}
\label{tab:fleet_scale_summary}
\tablepanel{%
\begin{tabular}{rrrrrlrrrr}
\toprule
\shortstack{Fleet\\scale} & E req. & Energy VSM & VSM-DLMP & Gain & Feas. & Weak red. & Q sup. & R head. & Svc util. \\
\midrule
0.7000 & 2.4360 & 1.1078 & 1.1078 & 0.0000 & yes & 0.0000 & 0.0000 & 0.0000 & 0.0000 \\
0.8500 & 2.9580 & 1.0097 & 1.0886 & 0.0789 & yes & 0.0000 & 0.0000 & 0.4536 & 0.0438 \\
1.0000 & 3.4800 & 0.9146 & 1.1577 & 0.2430 & yes & 0.5814 & 0.4700 & 1.5016 & 0.2005 \\
1.1000 & 3.8280 & 0.8524 & 1.0876 & 0.2352 & yes & 0.5814 & 0.4700 & 1.5230 & 0.2101 \\
1.2000 & 4.1760 & 0.8067 & 0.9389 & 0.1322 & no & 0.4480 & 0.6320 & 1.8332 & 0.2698 \\
1.3000 & 4.5240 & 0.7629 & 0.9230 & 0.1600 & no & 0.2000 & 0.5540 & 1.8828 & 0.2772 \\
1.4000 & 4.8720 & 0.7210 & 0.9752 & 0.2543 & no & 0.2760 & 0.9228 & 1.6600 & 0.3060 \\
\bottomrule
\end{tabular}%
}
\end{table}

\subsection{Network-size mobility screen}

\begin{figure}[H]
\centering
\includegraphics[width=0.86\linewidth]{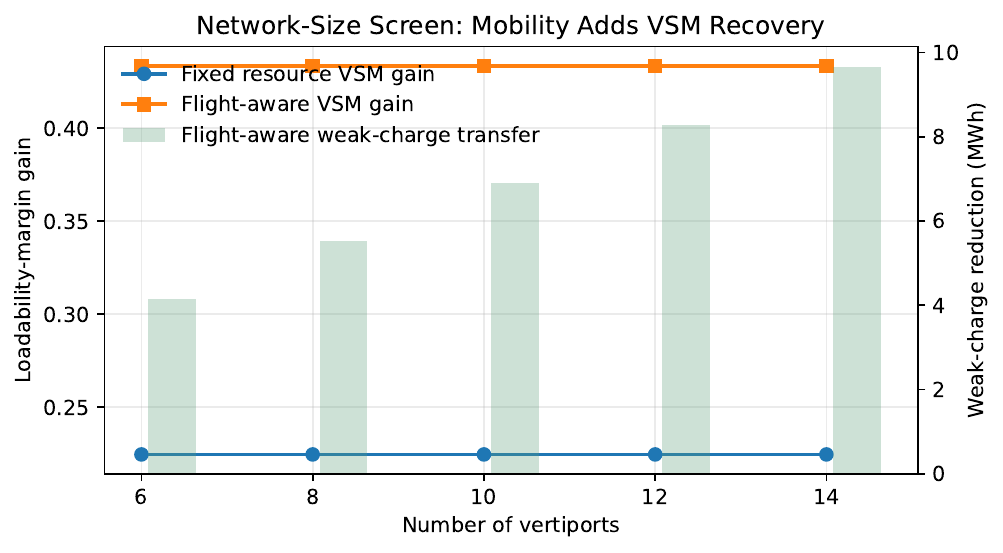}
\caption{Network-size screen separating fixed resources from flight-aware aircraft flexibility.}
\label{fig:network_scale}
\end{figure}

Table~\ref{tab:network_scale_summary} and Fig.~\ref{fig:network_scale} scale the
number of vertiports from 6 to 14 under a common VSM scarcity signal. This
screen separates two mechanisms that can otherwise be conflated. The
fixed-resource baseline has the same local Q/R service opportunity but forces
each aircraft replenishment demand to remain at its preferred weak vertiport.
The flight-aware case keeps the same feeder stress and scarcity signal, but
allows route-feasible strong-vertiport alternatives. Both cases serve all
delivery replenishment demand. Across all tested sizes, the fixed resource
improves the loadability margin by 0.2246 through local Q/R service but cannot
materially reduce weak-location charging. The flight-aware case improves the
margin by 0.4334 and its weak-location charging reduction grows from 4.14 MWh
at 6 vertiports to 9.66 MWh at 14 vertiports. This supports the main innovation
claim: the aircraft route network creates a scalable spatial-load-transfer
resource, not merely a larger stationary reactive-power resource.

\begin{table}[H]
\centering
\caption{Network-size screen separating fixed resources from flight-aware aircraft flexibility.}
\label{tab:network_scale_summary}
\tablepanel{%
\begin{tabular}{rrlrrrr}
\toprule
Row & Ports & Baseline & Dem. & Cand. & Energy VSM & \shortstack{Response\\VSM} \\
\midrule
1 & 6 & fixed resource & 6 & 18 & 0.9342 & 1.1589 \\
2 & 6 & flight aware & 6 & 54 & 0.9342 & 1.3677 \\
3 & 8 & fixed resource & 8 & 24 & 0.9342 & 1.1589 \\
4 & 8 & flight aware & 8 & 72 & 0.9342 & 1.3677 \\
5 & 10 & fixed resource & 10 & 30 & 0.9342 & 1.1589 \\
6 & 10 & flight aware & 10 & 90 & 0.9342 & 1.3677 \\
7 & 12 & fixed resource & 12 & 36 & 0.9342 & 1.1589 \\
8 & 12 & flight aware & 12 & 108 & 0.9342 & 1.3677 \\
9 & 14 & fixed resource & 14 & 42 & 0.9342 & 1.1589 \\
10 & 14 & flight aware & 14 & 126 & 0.9342 & 1.3677 \\
\bottomrule
\end{tabular}%
}
\vspace{4pt}
\tablepanel{%
\begin{tabular}{rrrrrl}
\toprule
Row & Gain & Weak red. & Q sup. & R head. & Served all \\
\midrule
1 & 0.2246 & 0.0000 & 3.8274 & 2.4000 & yes \\
2 & 0.4334 & 4.1400 & 3.8700 & 3.6076 & yes \\
3 & 0.2246 & 0.0000 & 5.1032 & 3.2000 & yes \\
4 & 0.4334 & 5.5200 & 5.1600 & 4.8101 & yes \\
5 & 0.2246 & 0.0000 & 6.3790 & 4.0000 & yes \\
6 & 0.4334 & 6.9000 & 6.4500 & 6.0126 & yes \\
7 & 0.2246 & 0.0000 & 7.6548 & 4.8000 & yes \\
8 & 0.4334 & 8.2800 & 7.7400 & 7.2151 & yes \\
9 & 0.2246 & 0.0000 & 8.9306 & 5.6000 & yes \\
10 & 0.4334 & 9.6600 & 9.0300 & 8.4176 & yes \\
\bottomrule
\end{tabular}%
}
\end{table}

\subsection{IEEE 33-bus feeder validation}

Table~\ref{tab:ieee33_summary} reports a validation case constructed from the
IEEE 33-bus distribution feeder. Weak vertiports are mapped to far-end feeder
buses and stronger alternatives are mapped closer to the substation. The
validation first compares energy-only charging against a VSM scarcity dispatch.
The scarcity dispatch improves the minimum loadability margin from 0.5427 to
0.6494, reduces weak-location charging, and procures reactive and reserve
support while serving all aircraft demands.

\begin{table}[H]
\centering
\caption{IEEE 33-bus feeder validation with VSM scarcity dispatch.}
\label{tab:ieee33_summary}
\tablepanel{%
\begin{tabular}{lrrrrrrr}
\toprule
Policy & Min VSM & Mean VSM & Min V0 & Weak ch. & Strong ch. & Q sup. & R head. \\
\midrule
energy & 0.5427 & 1.2308 & 0.8000 & 0.5300 & 0.0000 & 0.0000 & 0.0000 \\
scarcity & 0.6494 & 1.4535 & 0.8197 & 0.3150 & 0.2150 & 0.3920 & 0.1720 \\
\bottomrule
\end{tabular}%
}
\end{table}

At $1.25\times$ loading, Table~\ref{tab:ieee33_mobility_transfer_summary} isolates the mobility
mechanism on the same IEEE feeder under an active-power-only VSM signal. The
fixed-resource case forces every replenishment demand to remain at its preferred
weak vertiport. It can use active VSM prices for discharge but cannot move
charging, so weak charging remains 0.53 p.u.$\cdot$h and the margin reaches only 0.6488,
below the 0.72 target. The flight-aware case has the same loads and prices but
retains route-feasible strong alternatives. It transfers 0.31 p.u.$\cdot$h of charging
from weak to strong vertiports, reduces weak net active power, and restores the
margin to 0.7381 without procuring reactive support or headroom reserve. This
case directly supports the paper's main claim: aircraft mobility creates a
spatial load-transfer resource that a fixed charger or stationary storage unit
does not have.

\begin{table}[H]
\centering
\caption{IEEE 33-bus active-only mobility-transfer audit.}
\label{tab:ieee33_mobility_transfer_summary}
\tablepanel{%
\begin{tabular}{rllrlrr}
\toprule
Row & Resource & Policy & Min VSM & Feas. & Weak ch. & Strong ch. \\
\midrule
1 & fixed & energy & 0.5427 & no & 0.5300 & 0.0000 \\
2 & fixed & active-P & 0.6488 & no & 0.5300 & 0.0000 \\
3 & flight & energy & 0.5427 & no & 0.5300 & 0.0000 \\
4 & flight & active-P & 0.7381 & yes & 0.2200 & 0.3100 \\
\bottomrule
\end{tabular}%
}
\vspace{4pt}
\tablepanel{%
\begin{tabular}{rrrrrl}
\toprule
Row & Weak net & Disch. & Q sup. & R head. & Served all \\
\midrule
1 & 0.4736 & 0.1324 & 0.0000 & 0.0000 & yes \\
2 & 0.4720 & 0.1340 & 0.0000 & 0.0000 & yes \\
3 & 0.4736 & 0.1324 & 0.0000 & 0.0000 & yes \\
4 & 0.1620 & 0.1340 & 0.0000 & 0.0000 & yes \\
\bottomrule
\end{tabular}%
}
\end{table}

Table~\ref{tab:ieee33_mobility_robustness_summary} broadens the active-only
IEEE mobility audit across five feeder loading levels. The fixed-resource and
flight-aware cases use the same active VSM price and no Q/R service. Across
$1.10\times$--$1.30\times$ loading, flight-aware charging shifts 0.31 p.u.$\cdot$h from
weak to strong vertiports in every case and increases the loadability margin over the
fixed-resource response by at least 0.0845. The fixed-resource response restores
2 of 5 loading levels, whereas the flight-aware response restores 4 of 5. At
$1.30\times$ loading, even mobility alone is insufficient, but it still improves
the margin from 0.6143 to 0.6989. This converts the single-case audit into a
stress-family result: aircraft spatial load transfer has a repeatable VSM value
and a visible recovery boundary.

\begin{table}[H]
\centering
\caption{IEEE 33-bus active-only mobility robustness sweep.}
\label{tab:ieee33_mobility_robustness_summary}
\tablepanel{%
\begin{tabular}{rrrrrll}
\toprule
Row & Load scale & Energy VSM & \shortstack{Fixed\\active} & \shortstack{Flight\\active} & \shortstack{Fixed\\feas.} & \shortstack{Flight\\feas.} \\
\midrule
1 & 1.1000 & 0.6479 & 0.7615 & 0.8672 & yes & yes \\
2 & 1.1500 & 0.6113 & 0.7223 & 0.8222 & yes & yes \\
3 & 1.2000 & 0.5763 & 0.6848 & 0.7792 & no & yes \\
4 & 1.2500 & 0.5427 & 0.6488 & 0.7381 & no & yes \\
5 & 1.3000 & 0.5104 & 0.6143 & 0.6989 & no & no \\
\bottomrule
\end{tabular}%
}
\vspace{4pt}
\tablepanel{%
\begin{tabular}{rrrrrrl}
\toprule
Row & \shortstack{Flight\\gain} & Weak shift & \shortstack{Flight\\weak ch.} & \shortstack{Flight\\strong ch.} & Q/R svc. & Served all \\
\midrule
1 & 0.1058 & 0.3100 & 0.2200 & 0.3100 & 0.0000 & yes \\
2 & 0.0999 & 0.3100 & 0.2200 & 0.3100 & 0.0000 & yes \\
3 & 0.0944 & 0.3100 & 0.2200 & 0.3100 & 0.0000 & yes \\
4 & 0.0893 & 0.3100 & 0.2200 & 0.3100 & 0.0000 & yes \\
5 & 0.0845 & 0.3100 & 0.2200 & 0.3100 & 0.0000 & yes \\
\bottomrule
\end{tabular}%
}
\end{table}

\begin{figure}[H]
\centering
\includegraphics[width=0.86\linewidth]{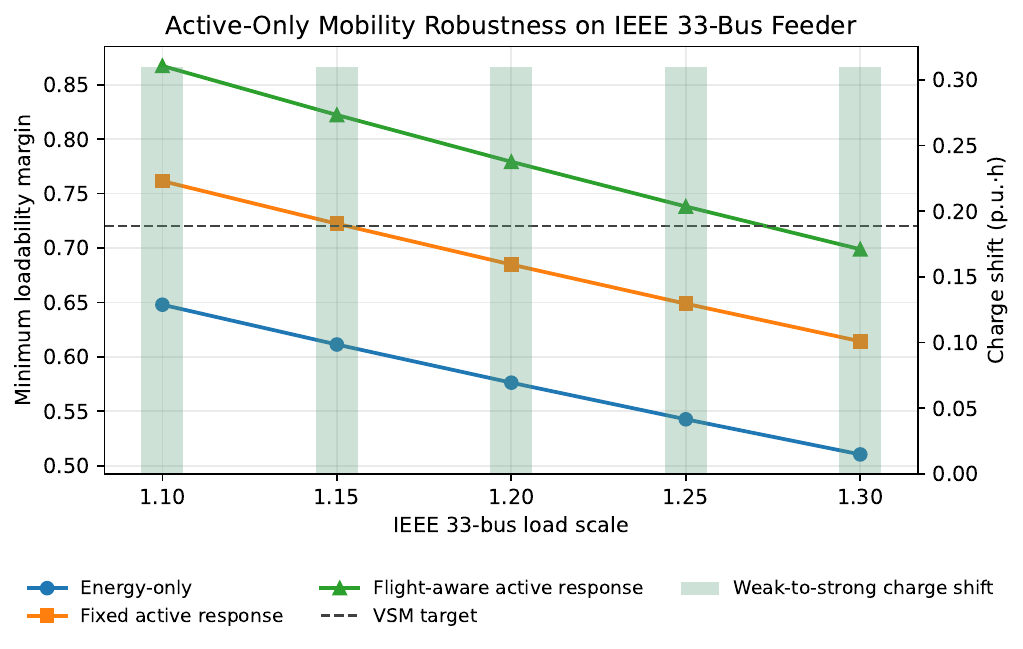}
\caption{IEEE 33-bus active-only mobility robustness sweep. The flight-aware
response uses the same active VSM signal as the fixed-resource response and no
Q/R service, but it repeatedly transfers charging from weak to stronger
vertiports and pushes the recovery boundary to heavier feeder loading.}
\label{fig:ieee33_mobility_robustness}
\end{figure}

Table~\ref{tab:ieee33_marginal_summary} adds a binding-time marginal audit on
the same IEEE 33-bus energy-only operating point. At the VSM-scarce binding
time, the weak far-end vertiports have mean
$\partial \lambda^{\max}/\partial P^{\mathrm{ch}}=-4.2218$, compared with
$-0.6845$ at stronger alternatives. Their mean reactive-support value is also
larger, $2.1798$ versus $0.2807$. Thus the same marginal-price direction used
in the compact feeder appears on the IEEE feeder: far-end charging is much more
damaging to loadability margin, and far-end reactive support has larger
loadability value.

\begin{table}[H]
\centering
\caption{IEEE 33-bus binding-time VSM marginal audit.}
\label{tab:ieee33_marginal_summary}
\tablepanel{%
\begin{tabular}{rrrrrrrrr}
\toprule
Bind t & Base lam. & VSM th. & \shortstack{Weak\\dlam/dP} & \shortstack{Strong\\dlam/dP} & \shortstack{Weak\\dlam/dQ} & \shortstack{Strong\\dlam/dQ} & P ratio & Q ratio \\
\midrule
2 & 0.5427 & 0.7200 & -4.2218 & -0.6845 & 2.1798 & 0.2807 & 6.1673 & 7.7666 \\
\bottomrule
\end{tabular}%
}
\end{table}

Table~\ref{tab:ieee33_full_market_summary} reports a full finite-difference
VSM-price-response market on the recoverable $1.15\times$ IEEE feeder case.
Unlike surrogate runs, every price update recomputes CPF finite-difference
marginals. Energy-only charging has screened margin 0.6113, below the 0.72 target.
The full market restores the nonlinear CPF-audited margin to 0.7223 while serving
all aircraft demands and procuring headroom reserve; the full Q/R policy also
procures 0.0545 p.u.$\cdot$h of reactive support. This reference validates that the
price-response mechanism itself transfers to the IEEE feeder, while its 378
pricing CPF evaluations motivate the one-cut and adaptive surrogate runs below.

\begin{table}[H]
\centering
\caption{IEEE 33-bus full finite-difference VSM-market reference on the recoverable case.}
\label{tab:ieee33_full_market_summary}
\tablepanel{%
\begin{tabular}{rrlrlrr}
\toprule
Row & Load scale & Policy & Min VSM & Feas. & Gain & Weak ch. \\
\midrule
1 & 1.1500 & energy & 0.6113 & no & 0.0000 & 0.5300 \\
2 & 1.1500 & P+R price & 0.7223 & yes & 0.1110 & 0.5300 \\
3 & 1.1500 & P+Q/R & 0.7223 & yes & 0.1110 & 0.5300 \\
\bottomrule
\end{tabular}%
}
\vspace{4pt}
\tablepanel{%
\begin{tabular}{rrrrrl}
\toprule
Row & Q sup. & R head. & \shortstack{Pricing\\CPF evals} & \shortstack{Marg.\\passes} & Served all \\
\midrule
1 & 0.0000 & 0.0000 & 0 & 0 & yes \\
2 & 0.0000 & 0.0980 & 378 & 7 & yes \\
3 & 0.0545 & 0.0980 & 378 & 7 & yes \\
\bottomrule
\end{tabular}%
}
\end{table}

\subsection{IEEE 33-bus surrogate market}

Table~\ref{tab:ieee33_surrogate_summary} applies the one-cut surrogate market
to the IEEE 33-bus feeder at two loading levels. In the recoverable
$1.15\times$ feeder case, energy-only charging has margin 0.6113 below the
0.72 target, while the surrogate-cut market reaches the same nonlinear CPF-audited margin, 0.7223, as the full finite-difference reference above. It
uses one CPF marginal pass for pricing, 54 CPF evaluations, versus 378
evaluations for the seven-pass full finite-difference reference. In the heavier
$1.25\times$ feeder case, the same surrogate market improves the screened margin
from 0.5427 to 0.6478 and reduces weak-location charging, but it remains below
the 0.72 target. We therefore test whether a second approximation at the new operating point improves recovery.

\begin{table}[H]
\centering
\caption{IEEE 33-bus one-cut surrogate VSM market recovery and boundary cases.}
\label{tab:ieee33_surrogate_summary}
\tablepanel{%
\begin{tabular}{rrlrrlr}
\toprule
Row & Load scale & Policy & Ref. VSM & Affine VSM & Feas. & Gain \\
\midrule
1 & 1.1500 & energy & 0.6113 & 0.6113 & no & 0.0000 \\
2 & 1.1500 & surrogate & 0.7223 & 0.7211 & yes & 0.1110 \\
3 & 1.2500 & energy & 0.5427 & 0.5427 & no & 0.0000 \\
4 & 1.2500 & surrogate & 0.6478 & 0.7024 & no & 0.1052 \\
\bottomrule
\end{tabular}%
}
\vspace{4pt}
\tablepanel{%
\begin{tabular}{rrrrrr}
\toprule
Row & Weak ch. & Q sup. & R head. & \shortstack{Pricing\\CPF evals} & \shortstack{Eval red.\\\%} \\
\midrule
1 & 0.5300 & 0.0000 & 0.0000 & 0 & 100.0000 \\
2 & 0.5300 & 0.0300 & 0.0980 & 54 & 85.7143 \\
3 & 0.5300 & 0.0000 & 0.0000 & 0 & 100.0000 \\
4 & 0.4500 & 0.0980 & 0.1780 & 54 & 85.7143 \\
\bottomrule
\end{tabular}%
}
\end{table}

Table~\ref{tab:ieee33_adaptive_surrogate_summary} closes this gap with an
adaptive two-cut surrogate on the heavier $1.25\times$ IEEE feeder case. The
first cut is built at the energy-only dispatch. After four updates the algorithm adds a second cut at the
selected candidate and reuses the lower envelope of both cuts
for subsequent price updates. The adaptive market restores the nonlinear CPF-audited margin from 0.6478 under the one-cut market to 0.7243, above the
0.72 target, while reducing weak-location charging and increasing Q/headroom
support. It also reduces the surrogate optimism gap from 0.0545 to 0.0088
using two CPF marginal passes, 108 pricing evaluations, versus 432 evaluations
for doing a fresh finite-difference marginal pass at every price iteration.
This result is important for the paper's scalability claim: one-cut affine
pricing is sufficient for moderate feeder stress, while adaptive cuts recover
the heavier boundary case without reverting to full repeated CPF marginals.

\begin{table}[H]
\centering
\caption{IEEE 33-bus adaptive multi-cut surrogate recovery of the heavy boundary case.}
\label{tab:ieee33_adaptive_surrogate_summary}
\tablepanel{%
\begin{tabular}{rrlrrrl}
\toprule
Row & Load scale & Policy & Ref. VSM & Affine VSM & Aff.-true & Feas. \\
\midrule
1 & 1.2500 & energy & 0.5427 & 0.5427 & 0.0000 & no \\
2 & 1.2500 & one-cut & 0.6478 & 0.7024 & 0.0545 & no \\
3 & 1.2500 & adaptive & 0.7243 & 0.7331 & 0.0088 & yes \\
\bottomrule
\end{tabular}%
}
\vspace{4pt}
\tablepanel{%
\begin{tabular}{rrrrrrrr}
\toprule
Row & Gain & Weak ch. & Q sup. & R head. & Cuts & \shortstack{Pricing\\CPF evals} & \shortstack{Eval red.\\\%} \\
\midrule
1 & 0.0000 & 0.5300 & 0.0000 & 0.0000 & 0 & 0 & 100.0000 \\
2 & 0.1052 & 0.4500 & 0.0980 & 0.1780 & 1 & 54 & 85.7143 \\
3 & 0.1816 & 0.4000 & 0.1695 & 0.3270 & 2 & 108 & 75.0000 \\
\bottomrule
\end{tabular}%
}
\end{table}

\begin{figure}[H]
\centering
\includegraphics[width=0.86\linewidth]{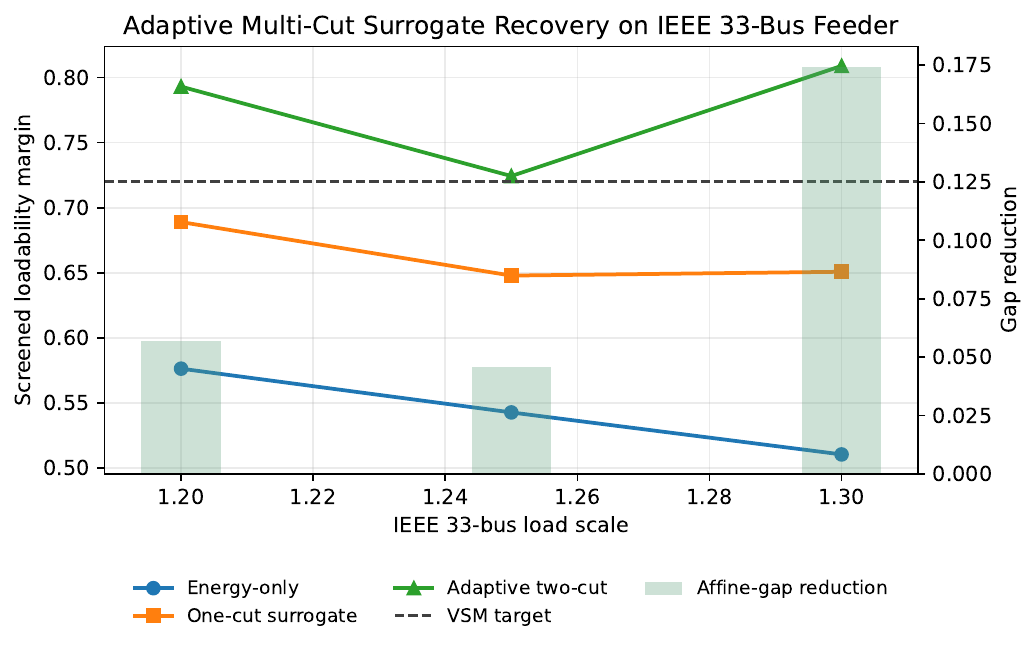}
\caption{IEEE 33-bus adaptive multi-cut surrogate loading sweep. The one-cut
surrogate improves all heavy cases but remains below the VSM target, while the
adaptive two-cut surrogate restores every tested loading level with fewer CPF
pricing evaluations than repeated finite-difference marginal refreshes.}
\label{fig:ieee33_adaptive_surrogate_sweep}
\end{figure}

Table~\ref{tab:ieee33_adaptive_surrogate_sweep_summary} and
Fig.~\ref{fig:ieee33_adaptive_surrogate_sweep} extend the adaptive comparison
from a single boundary point to three heavy IEEE loading levels. At
$1.20\times$, $1.25\times$, and $1.30\times$ loading, the one-cut surrogate
improves the nonlinear CPF-audited margin but remains below the 0.72 target in every
case. The adaptive two-cut surrogate restores all three cases, with screened
margins of 0.7931, 0.7243, and 0.8089. The minimum two-cut gain over one-cut
is 0.0765, and the overestimate of the margin is reduced at every load level.
Each adaptive clearing uses 108 pricing CPF evaluations, compared with 432
evaluations for refreshing finite-difference marginals at every candidate
iteration. This sweep turns the adaptive result into a repeated heavy-loading
evidence family rather than a single-point repair.

\begin{table}[H]
\centering
\caption{IEEE 33-bus adaptive multi-cut surrogate loading sweep.}
\label{tab:ieee33_adaptive_surrogate_sweep_summary}
\tablepanel{%
\begin{tabular}{rrrrrll}
\toprule
Row & Load scale & Energy VSM & \shortstack{One-cut\\VSM} & \shortstack{Two-cut\\VSM} & One feas. & Two feas. \\
\midrule
1 & 1.2000 & 0.5763 & 0.6890 & 0.7931 & no & yes \\
2 & 1.2500 & 0.5427 & 0.6478 & 0.7243 & no & yes \\
3 & 1.3000 & 0.5104 & 0.6508 & 0.8089 & no & yes \\
\bottomrule
\end{tabular}%
}
\vspace{4pt}
\tablepanel{%
\begin{tabular}{rrrrrrrr}
\toprule
Row & Two-over-one & One gap & Two gap & Two Q & Two R & \shortstack{Two-cut\\CPF evals} & \shortstack{Two eval\\red. \%} \\
\midrule
1 & 0.1041 & 0.0568 & 0.0000 & 0.1320 & 0.2260 & 108 & 75.0000 \\
2 & 0.0765 & 0.0545 & 0.0088 & 0.1695 & 0.3270 & 108 & 75.0000 \\
3 & 0.1582 & 0.2009 & 0.0267 & 0.2320 & 0.3640 & 108 & 75.0000 \\
\bottomrule
\end{tabular}%
}
\end{table}

\begin{figure}[H]
\centering
\includegraphics[width=0.86\linewidth]{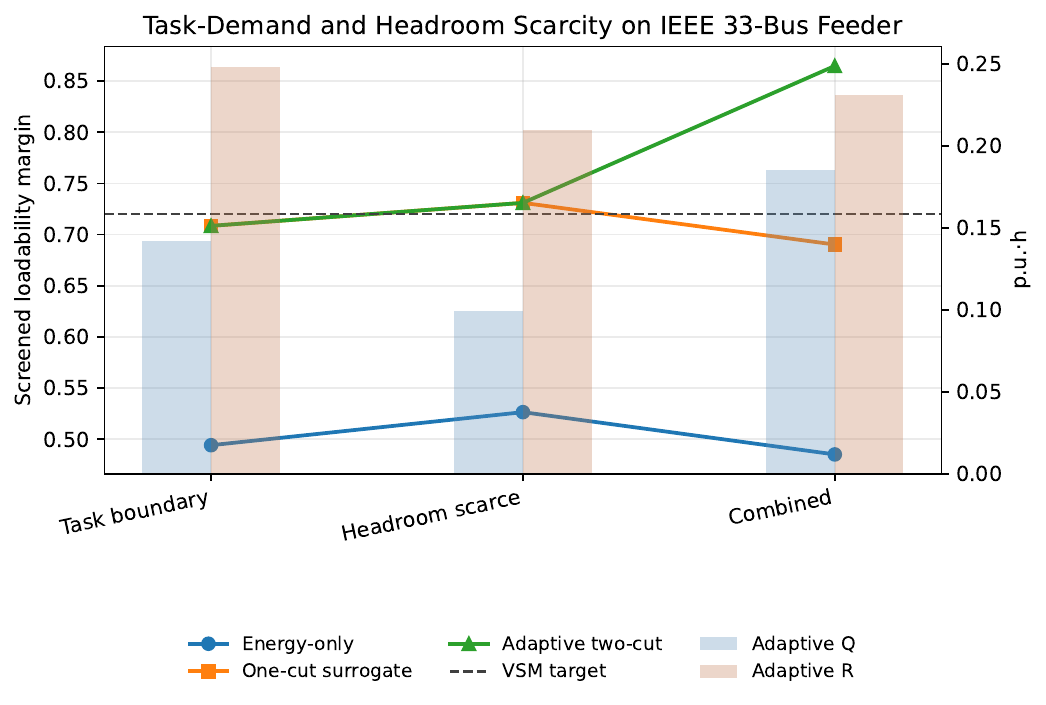}
\caption{IEEE 33-bus task-demand and headroom-scarcity scenario family. The
combined aircraft-task and converter-headroom stress case requires the adaptive
two-cut surrogate, while the task-shift boundary is improved but not fully
restored.}
\label{fig:ieee33_task_headroom_scenarios}
\end{figure}

Table~\ref{tab:ieee33_task_headroom_summary} and
Fig.~\ref{fig:ieee33_task_headroom_scenarios} add a scenario-family stress test
that varies aircraft task demand, weak-end recharge-window timing, and
converter headroom scarcity on the IEEE feeder. This is closer to the paper's
low-altitude aircraft claim than a pure loading sweep: the difficult cases come
from where and when aircraft must replenish energy, and from how much inverter
headroom remains available for Q/R services. One-cut surrogate pricing improves
all three scenarios by at least 0.2045 but restores only one of them. Adaptive
two-cut pricing restores two of three scenarios. In the combined task/headroom
case, adaptive pricing raises the nonlinear CPF-audited margin from 0.6902 under the
one-cut surrogate to 0.8648, while using 0.1853 p.u.$\cdot$h of reactive support and
0.2308 p.u.$\cdot$h of headroom reserve. The task-shift boundary remains below the
0.72 target even after adaptive pricing, at 0.7085; we report it explicitly as
a boundary rather than hiding it. All scenario demands are served.

\begin{table}[H]
\centering
\caption{IEEE 33-bus task-demand and headroom-scarcity scenario family.}
\label{tab:ieee33_task_headroom_summary}
\tablepanel{%
\begin{tabular}{rlrrrrrr}
\toprule
Row & Scenario & Load scale & E req. & Headroom & \shortstack{Shifted\\weak} & Energy VSM & \shortstack{One-cut\\VSM} \\
\midrule
1 & task-boundary & 1.2000 & 0.6754 & 1.0000 & 3 & 0.4941 & 0.7085 \\
2 & headroom & 1.2500 & 0.5724 & 0.7500 & 0 & 0.5264 & 0.7309 \\
3 & combined & 1.2200 & 0.6461 & 0.8500 & 3 & 0.4851 & 0.6902 \\
\bottomrule
\end{tabular}%
}
\vspace{4pt}
\tablepanel{%
\begin{tabular}{rrllrrrr}
\toprule
Row & \shortstack{Two-cut\\VSM} & One feas. & Two feas. & Two-over-one & Two Q & Two R & \shortstack{Two-cut\\CPF evals} \\
\midrule
1 & 0.7085 & no & no & 0.0000 & 0.1420 & 0.2481 & 108 \\
2 & 0.7309 & yes & yes & 0.0000 & 0.0990 & 0.2096 & 108 \\
3 & 0.8648 & no & yes & 0.1745 & 0.1853 & 0.2308 & 108 \\
\bottomrule
\end{tabular}%
}
\end{table}

Table~\ref{tab:ieee33_task_headroom_full_fd_summary} adds a three-scenario
task/headroom full finite-difference spot-check on the task-shift boundary,
headroom-scarce, and combined stress cases. It reruns the complete
finite-difference VSM price-response loop with fresh CPF marginal refreshes at
each market iteration. All three cases are VSM-scarce under the energy-only
dispatch. In the task-shift boundary, the one-cut and adaptive surrogate
selected dispatches both reach 0.7085 and remain below target, while the full
finite-difference market reaches 0.8830. In the headroom-scarce case, one-cut,
adaptive, and full finite-difference pricing all restore the target at 0.7309
under explicit converter headroom scarcity. In the combined stress case, the
one-cut surrogate reaches 0.6902, the adaptive surrogate reaches 0.8648, and
the full finite-difference market reaches 0.9193. The no-Q-payment variants
also recover all three cases through headroom reserve. The full
finite-difference dispatches select iterations 6, 2, and 6, use
Q/headroom-reserve service of 0.1220/0.2135 p.u.$\cdot$h, 0.1155/0.2040 p.u.$\cdot$h, and
0.1360/0.1747 p.u.$\cdot$h, and report 1134 total pricing CPF evaluations with
1250.7 s measured runtime.

\begin{table}[H]
\centering
\caption{IEEE 33-bus task/headroom full finite-difference spot-check.}
\label{tab:ieee33_task_headroom_full_fd_summary}
\tablepanel{%
\begin{tabular}{rlrrrrrrr}
\toprule
Row & Scenario & Load scale & E req. & Headroom & \shortstack{Shifted\\weak} & Energy VSM & \shortstack{One-cut\\VSM} & \shortstack{Two-cut\\VSM} \\
\midrule
1 & task-boundary & 1.2000 & 0.6754 & 1.0000 & 3 & 0.4941 & 0.7085 & 0.7085 \\
2 & headroom & 1.2500 & 0.5724 & 0.7500 & 0 & 0.5264 & 0.7309 & 0.7309 \\
3 & combined & 1.2200 & 0.6461 & 0.8500 & 3 & 0.4851 & 0.6902 & 0.8648 \\
\bottomrule
\end{tabular}%
}
\vspace{4pt}
\tablepanel{%
\begin{tabular}{rrrlrrrrrr}
\toprule
Row & \shortstack{Full-FD\\no-Q} & \shortstack{Full-FD\\VSM} & \shortstack{Full-FD\\feas.} & \shortstack{Full-FD\\gain} & Full-FD Q & Full-FD R & Sel. iter. & \shortstack{Pricing\\CPF evals} & Runtime s \\
\midrule
1 & 0.8697 & 0.8830 & yes & 0.1746 & 0.1220 & 0.2135 & 6 & 378 & 435.2092 \\
2 & 0.7309 & 0.7309 & yes & 0.0000 & 0.1155 & 0.2040 & 2 & 378 & 367.3074 \\
3 & 0.8914 & 0.9193 & yes & 0.0545 & 0.1360 & 0.1747 & 6 & 378 & 448.1951 \\
\bottomrule
\end{tabular}%
}
\end{table}

\begin{figure}[H]
\centering
\includegraphics[width=0.86\linewidth]{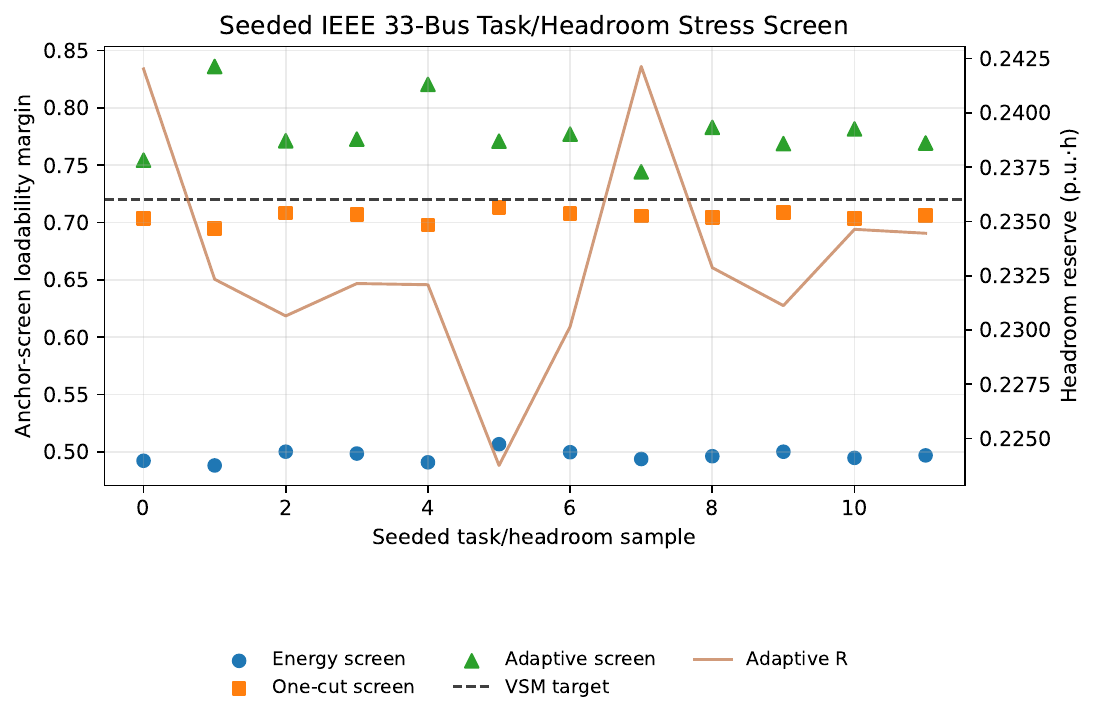}
\caption{IEEE 33-bus seeded stochastic task/headroom anchor-screen. The screen
uses the CPF-audited task/headroom scenario family as anchors and tests sampled
aircraft-demand, recharge-window, and headroom perturbations.}
\label{fig:ieee33_stochastic_task_headroom}
\end{figure}

Table~\ref{tab:ieee33_stochastic_task_headroom_summary} and
Fig.~\ref{fig:ieee33_stochastic_task_headroom} add a seeded stochastic
task/headroom screen on the same IEEE feeder. To keep the claim scope precise,
this screen is not reported as a fresh CPF-audited market for each sample.
Instead, it uses inverse-distance interpolation from the CPF-audited
task/headroom anchor family above. The purpose is to test whether the anchor
evidence is fragile to sampled task-demand, weak-window, and headroom
perturbations. Across 12 seeded samples, energy-only and one-cut screens remain
below the 0.72 VSM target in all samples, while the adaptive anchor-screen
restores all samples. The lower quartile margin rises from 0.7037 under
one-cut pricing to 0.7692 under the adaptive screen, with mean adaptive Q and
headroom-reserve use of 0.1519 p.u.$\cdot$h and 0.2332 p.u.$\cdot$h.

\begin{table}[H]
\centering
\caption{IEEE 33-bus seeded stochastic task/headroom anchor-screen.}
\label{tab:ieee33_stochastic_task_headroom_summary}
\tablepanel{%
\begin{tabular}{rlrrrrr}
\toprule
Row & Policy & Scen. & \shortstack{Feas.\\scen.} & Worst VSM & P25 VSM & Med. VSM \\
\midrule
1 & energy screen & 12 & 0 & 0.4883 & 0.4935 & 0.4967 \\
2 & one-cut screen & 12 & 0 & 0.6947 & 0.7037 & 0.7059 \\
3 & adaptive screen & 12 & 12 & 0.7442 & 0.7692 & 0.7720 \\
\bottomrule
\end{tabular}%
}
\vspace{4pt}
\tablepanel{%
\begin{tabular}{rrllrr}
\toprule
Row & Mean gain & Mean Q & Mean R & \shortstack{CPF\\evals/scen.} & \shortstack{Eval red.\\\%} \\
\midrule
1 & 0.0000 & 0.0000 & 0.0000 & 0 & 100.0000 \\
2 & 0.2085 & -- & -- & 54 & 85.7143 \\
3 & 0.2825 & 0.1519 & 0.2332 & 108 & 75.0000 \\
\bottomrule
\end{tabular}%
}
\end{table}

Table~\ref{tab:ieee33_adversarial_task_headroom_summary} adds an adversarial
task/headroom anchor-screen. The screen evaluates the Cartesian grid
$\{1.20,1.25,1.30\}$ for feeder loading, $\{1.10,1.20,1.30\}$ for weak-task
demand scaling, and $\{0.70,0.80,0.90\}$ for converter headroom, giving 27
stress points. The grid also compresses weak-end recharge windows when weak
task demand or headroom stress is high, producing 72 shifted weak-end demands.
Energy-only and one-cut screens restore 0 of 27 adversarial points. Adaptive
two-cut pricing restores all 27, with worst screened VSM 0.7593 and P25 VSM
0.7778. The adaptive screen uses mean Q/headroom-reserve service of
0.1521/0.2304 p.u.$\cdot$h and 108/432 pricing/reference CPF evaluations per
adversarial sample. This is an adversarial task/headroom anchor-screen, not a
fresh CPF-audited market run and not a full finite-difference market family.

\begin{table}[H]
\centering
\caption{IEEE 33-bus adversarial task/headroom anchor-screen.}
\label{tab:ieee33_adversarial_task_headroom_summary}
\tablepanel{%
\begin{tabular}{rlrrrrrrl}
\toprule
Row & Policy & Samples & Feas. & Worst VSM & P25 VSM & Med. VSM & Mean gain & \shortstack{Mean gain\\vs one} \\
\midrule
1 & energy screen & 27 & 0 & 0.4901 & 0.4932 & 0.4963 & 0.0000 & -- \\
2 & one-cut screen & 27 & 0 & 0.6975 & 0.7021 & 0.7038 & 0.2075 & -- \\
3 & adaptive screen & 27 & 27 & 0.7593 & 0.7778 & 0.7836 & 0.2908 & 0.0833 \\
\bottomrule
\end{tabular}%
}
\vspace{4pt}
\tablepanel{%
\begin{tabular}{rrrrrrrrrr}
\toprule
Row & Mean Q & Mean R & \shortstack{Mean E\\req.} & \shortstack{Min\\headroom} & \shortstack{Max weak\\scale} & \shortstack{Shifted\\weak} & \shortstack{CPF\\evals/sample} & \shortstack{Ref\\evals/sample} & \shortstack{Eval red.\\\%} \\
\midrule
1 & 0.0000 & 0.0000 & 0.6805 & 0.7000 & 1.3000 & 72 & 0 & 0 & 100.0000 \\
2 & 0.0000 & 0.0000 & 0.6805 & 0.7000 & 1.3000 & 72 & 54 & 432 & 85.7143 \\
3 & 0.1521 & 0.2304 & 0.6805 & 0.7000 & 1.3000 & 72 & 108 & 432 & 75.0000 \\
\bottomrule
\end{tabular}%
}
\end{table}

Table~\ref{tab:ieee33_adversarial_fresh_summary} adds a fresh selected-dispatch
audit of six adversarial grid corners. It selects two headroom-dominated, two
weak-task-demand, and two combined high-stress corners, reruns the one-cut and
adaptive surrogate markets, and audits each selected dispatch with nonlinear CPF/VSM.
Energy-only charging is VSM scarce in all six samples, with maximum screened margin
0.4983. One-cut pricing restores only 1 of 6 selected adversarial corners,
whereas adaptive two-cut pricing restores all 6. The weak-task selected corner
is an adaptive-needed case: the screened margin rises from 0.7144 under one-cut
pricing to 0.8691 under adaptive pricing. The high-load weak-task case remains
near the boundary but crosses the threshold, rising from 0.6734 to 0.7207, and
the combined extreme case rises from 0.6767 to 0.8032. The audit uses mean
adaptive Q/headroom-reserve service of 0.1367/0.1959 p.u.$\cdot$h and 108/432
pricing/reference CPF evaluations per selected sample. This is an adversarial
fresh selected-dispatch audit, not a full finite-difference market family.

\begin{table}[H]
\centering
\caption{IEEE 33-bus adversarial fresh selected-dispatch audit.}
\label{tab:ieee33_adversarial_fresh_summary}
\tablepanel{%
\begin{tabular}{rllrrrrrr}
\toprule
Row & Sample & Family & Load scale & E req. & Headroom & Weak scale & \shortstack{Shifted\\weak} & Energy VSM \\
\midrule
1 & adv headroom & headroom corner & 1.2000 & 0.6180 & 0.7000 & 1.1000 & 3 & 0.4983 \\
2 & adv headroom high & headroom corner & 1.2500 & 0.6180 & 0.7000 & 1.1000 & 3 & 0.4675 \\
3 & adv weak-task & weak-task corner & 1.2000 & 0.7303 & 0.9000 & 1.3000 & 3 & 0.4877 \\
4 & adv weak high & weak-task corner & 1.2500 & 0.7303 & 0.9000 & 1.3000 & 3 & 0.4573 \\
5 & adv combined mid & combined corner & 1.2500 & 0.7303 & 0.7000 & 1.3000 & 3 & 0.4675 \\
6 & adv combined extreme & combined corner & 1.3000 & 0.7510 & 0.7000 & 1.3000 & 3 & 0.4374 \\
\bottomrule
\end{tabular}%
}
\vspace{4pt}
\tablepanel{%
\begin{tabular}{rrrllrrrrr}
\toprule
Row & \shortstack{One-cut\\VSM} & \shortstack{Two-cut\\VSM} & One feas. & Two feas. & Two-over-one & Two Q & Two R & \shortstack{Two-cut\\CPF evals} & \shortstack{Ref. CPF\\evals} \\
\midrule
1 & 0.7220 & 1.0044 & yes & yes & 0.2825 & 0.1526 & 0.1851 & 108 & 432 \\
2 & 0.6643 & 0.8636 & no & yes & 0.1994 & 0.1526 & 0.1900 & 108 & 432 \\
3 & 0.7144 & 0.8691 & no & yes & 0.1547 & 0.1825 & 0.2394 & 108 & 432 \\
4 & 0.6734 & 0.7207 & no & yes & 0.0474 & 0.1278 & 0.2160 & 108 & 432 \\
5 & 0.7182 & 0.7277 & no & yes & 0.0094 & 0.0994 & 0.1718 & 108 & 432 \\
6 & 0.6767 & 0.8032 & no & yes & 0.1265 & 0.1050 & 0.1732 & 108 & 432 \\
\bottomrule
\end{tabular}%
}
\end{table}

We rerun one-cut and adaptive surrogate markets on six complementary
mid-axis and high-load adversarial samples and check the selected dispatches
with nonlinear CPF/VSM. One-cut pricing restores 1 of 6 samples and adaptive
two-cut pricing restores 3 of 6. The restored extension samples reach VSM
0.7403, 0.7261, and 0.7618, while three samples remain explicit unrecovered
boundaries, including the high-load weak-task extension at 0.6792. Mean
adaptive Q/headroom-reserve service is 0.1273/0.1959 p.u.$\cdot$h with 108/432
pricing/reference CPF evaluations per selected sample.

Table~\ref{tab:ieee33_adversarial_full_fd_summary} adds a three-sample
adversarial full finite-difference spot-check. It reruns the complete
finite-difference price-response loop on the high-load headroom corner,
high-load weak-task corner, and combined extreme corner from the adversarial
fresh audit. Energy-only charging is VSM scarce in all three samples, while
full-FD pricing restores all three: the high-load headroom corner reaches
0.9037, the high-load weak-task boundary reaches 0.7207, and the combined
extreme corner reaches 0.7274. The combined case is informative because the
full-FD price-response loop restores the target but remains below the adaptive
selected-dispatch audit value of 0.8032; we therefore report it as a restored
full-FD boundary, not as dominance over the adaptive selected-dispatch audit.
The selected full-FD dispatches use Q/headroom-reserve service with mean
0.1219/0.1793 p.u.$\cdot$h, use 1134 total pricing CPF evaluations, and require
1463.4 s measured runtime.

\begin{table}[H]
\centering
\caption{IEEE 33-bus adversarial full finite-difference spot-check.}
\label{tab:ieee33_adversarial_full_fd_summary}
\tablepanel{%
\begin{tabular}{rllrrrrrrrr}
\toprule
Row & Sample & Family & Load scale & E req. & Headroom & Weak scale & \shortstack{Shifted\\weak} & Energy VSM & \shortstack{One-cut\\VSM} & \shortstack{Two-cut\\VSM} \\
\midrule
1 & adv headroom high & headroom corner & 1.2500 & 0.6180 & 0.7000 & 1.1000 & 3 & 0.4675 & 0.6643 & 0.8636 \\
2 & adv weak high & weak-task corner & 1.2500 & 0.7303 & 0.9000 & 1.3000 & 3 & 0.4573 & 0.6734 & 0.7207 \\
3 & adv combined extreme & combined corner & 1.3000 & 0.7510 & 0.7000 & 1.3000 & 3 & 0.4374 & 0.6767 & 0.8032 \\
\bottomrule
\end{tabular}%
}
\vspace{4pt}
\tablepanel{%
\begin{tabular}{rrrlrrrrrr}
\toprule
Row & \shortstack{Full-FD\\no-Q} & \shortstack{Full-FD\\VSM} & \shortstack{Full-FD\\feas.} & \shortstack{Full-FD\\gain} & Full-FD Q & Full-FD R & Sel. iter. & \shortstack{Pricing\\CPF evals} & Runtime s \\
\midrule
1 & 0.8817 & 0.9037 & yes & 0.0401 & 0.1120 & 0.1511 & 6 & 378 & 478.9233 \\
2 & 0.7088 & 0.7207 & yes & 0.0000 & 0.1278 & 0.2160 & 2 & 378 & 473.8354 \\
3 & 0.5225 & 0.7274 & yes & -0.0757 & 0.1260 & 0.1707 & 5 & 378 & 510.5979 \\
\bottomrule
\end{tabular}%
}
\end{table}

Table~\ref{tab:ieee33_distribution_shift_summary} adds a deliberately heavier
distribution-shift task/headroom anchor-screen. The shifted samples are grouped
into weak-task tails, headroom tails, and combined tails, and are more severe
than the seeded reference screen: the upper-quartile weak-demand scale rises
from 1.165 to 1.222, the minimum headroom scale falls from 0.77 to 0.69, and the
number of compressed weak-end task windows rises from 21 to 45. Energy-only
charging remains VSM scarce in all 18 shifted samples. One-cut pricing restores
2 of 18 samples, whereas adaptive two-cut pricing restores 16 of 18. The
lower-tail margin also improves: the 25\% lower-tail mean rises from 0.7015
under one-cut pricing to 0.7319 under adaptive pricing, and P25 rises from
0.7042 to 0.7491. In the combined tail, adaptive pricing restores all six
samples with mean Q/headroom-reserve service of 0.1527/0.2307 p.u.$\cdot$h. The
weak-task tail still contains two unrecovered boundary samples, with the worst
adaptive screened margin at 0.7120. This is a distribution-shift
task/headroom anchor-screen, not a fresh CPF-audited market run for every
shifted sample and not a full finite-difference market family.

\begin{table}[H]
\centering
\caption{IEEE 33-bus distribution-shift task/headroom anchor-screen.}
\label{tab:ieee33_distribution_shift_summary}
\tablepanel{%
\begin{tabular}{rllrrrrrr}
\toprule
Row & Family & Policy & Samples & Feas. & Worst VSM & CVaR25 VSM & P25 VSM & Med. VSM \\
\midrule
1 & weak-task tail & energy screen & 6 & 0 & 0.4911 & 0.4920 & 0.4929 & 0.4933 \\
2 & weak-task tail & one-cut screen & 6 & 0 & 0.6997 & 0.7019 & 0.7042 & 0.7046 \\
3 & weak-task tail & adaptive screen & 6 & 4 & 0.7120 & 0.7134 & 0.7223 & 0.7488 \\
4 & headroom tail & energy screen & 6 & 0 & 0.4906 & 0.4968 & 0.5037 & 0.5065 \\
5 & headroom tail & one-cut screen & 6 & 2 & 0.6973 & 0.7034 & 0.7102 & 0.7130 \\
6 & headroom tail & adaptive screen & 6 & 6 & 0.7400 & 0.7439 & 0.7527 & 0.7732 \\
7 & combined tail & energy screen & 6 & 0 & 0.4950 & 0.4955 & 0.4963 & 0.4971 \\
8 & combined tail & one-cut screen & 6 & 0 & 0.7023 & 0.7033 & 0.7043 & 0.7046 \\
9 & combined tail & adaptive screen & 6 & 6 & 0.7822 & 0.7833 & 0.7847 & 0.7876 \\
10 & all shifted & energy screen & 18 & 0 & 0.4906 & 0.4922 & 0.4937 & 0.4965 \\
11 & all shifted & one-cut screen & 18 & 2 & 0.6973 & 0.7015 & 0.7042 & 0.7059 \\
12 & all shifted & adaptive screen & 18 & 16 & 0.7120 & 0.7319 & 0.7491 & 0.7806 \\
\bottomrule
\end{tabular}%
}
\vspace{4pt}
\tablepanel{%
\begin{tabular}{rrrrrrrr}
\toprule
Row & Mean gain & Mean Q & Mean R & \shortstack{Mean E\\req.} & \shortstack{Min\\headroom} & \shortstack{Shifted\\weak} & \shortstack{CPF\\evals/sample} \\
\midrule
1 & 0.0000 & 0.0000 & 0.0000 & 0.6837 & 0.8664 & 18 & 0 \\
2 & 0.2118 & 0.0000 & 0.0000 & 0.6837 & 0.8664 & 18 & 54 \\
3 & 0.2541 & 0.1510 & 0.2425 & 0.6837 & 0.8664 & 18 & 108 \\
4 & 0.0000 & 0.0000 & 0.0000 & 0.6019 & 0.6872 & 9 & 0 \\
5 & 0.2061 & 0.0000 & 0.0000 & 0.6019 & 0.6872 & 9 & 54 \\
6 & 0.2659 & 0.1344 & 0.2221 & 0.6019 & 0.6872 & 9 & 108 \\
7 & 0.0000 & 0.0000 & 0.0000 & 0.7225 & 0.7447 & 18 & 0 \\
8 & 0.2076 & 0.0000 & 0.0000 & 0.7225 & 0.7447 & 18 & 54 \\
9 & 0.2916 & 0.1527 & 0.2307 & 0.7225 & 0.7447 & 18 & 108 \\
10 & 0.0000 & 0.0000 & 0.0000 & 0.6694 & 0.6872 & 45 & 0 \\
11 & 0.2085 & 0.0000 & 0.0000 & 0.6694 & 0.6872 & 45 & 54 \\
12 & 0.2705 & 0.1460 & 0.2317 & 0.6694 & 0.6872 & 45 & 108 \\
\bottomrule
\end{tabular}%
}
\end{table}

Table~\ref{tab:ieee33_distribution_shift_fresh_summary} adds a
distribution-shift fresh selected-dispatch audit. It selects two representative
samples from each shifted family and reruns the one-cut and adaptive surrogate
markets rather than only screening against fixed anchors. Each selected dispatch
is then audited with nonlinear CPF/VSM evaluation. Energy-only charging is VSM
scarce in all six samples, with a maximum energy-only margin of 0.5058. One-cut
pricing restores 1 of 6 samples, while adaptive two-cut pricing restores 5 of
6. The headroom and combined tails recover in all four selected samples under
adaptive pricing, with mean adaptive Q/headroom-reserve service of
0.1430/0.2260 p.u.$\cdot$h across the audit. The weak-task tail boundary remains
visible: sample \texttt{weak\_task\_tail\_05} reaches 0.7128 after adaptive
pricing and remains below the 0.72 target. Each adaptive shifted sample uses
108 pricing CPF evaluations versus 432 reference marginal evaluations. This is
a distribution-shift fresh selected-dispatch audit, not a full
finite-difference market family.

\begin{table}[H]
\centering
\caption{IEEE 33-bus distribution-shift fresh selected-dispatch multi-cut audit.}
\label{tab:ieee33_distribution_shift_fresh_summary}
\tablepanel{%
\begin{tabular}{rllrrrrrr}
\toprule
Row & Sample & Family & Load scale & E req. & Headroom & \shortstack{Shifted\\weak} & Energy VSM & \shortstack{One-cut\\VSM} \\
\midrule
1 & weak tail 00 & weak-task tail & 1.2295 & 0.6486 & 0.9757 & 3 & 0.4790 & 0.6840 \\
2 & weak tail 05 & weak-task tail & 1.1947 & 0.6809 & 0.9901 & 3 & 0.4968 & 0.7128 \\
3 & headroom 01 & headroom tail & 1.2676 & 0.5907 & 0.6872 & 0 & 0.5058 & 0.7170 \\
4 & headroom 02 & headroom tail & 1.2073 & 0.6491 & 0.7292 & 3 & 0.4938 & 0.6992 \\
5 & combined 00 & combined tail & 1.2577 & 0.7001 & 0.8191 & 3 & 0.4561 & 0.6662 \\
6 & combined 03 & combined tail & 1.2420 & 0.7809 & 0.7447 & 3 & 0.4658 & 0.7256 \\
\bottomrule
\end{tabular}%
}
\vspace{4pt}
\tablepanel{%
\begin{tabular}{rrllrrrrr}
\toprule
Row & \shortstack{Two-cut\\VSM} & One feas. & Two feas. & Two-over-one & Gap red. & Two Q & Two R & \shortstack{Two-cut\\CPF evals} \\
\midrule
1 & 0.8562 & no & yes & 0.1722 & 0.1984 & 0.2119 & 0.2649 & 108 \\
2 & 0.7128 & no & no & 0.0000 & 0.2622 & 0.1406 & 0.2407 & 108 \\
3 & 0.8482 & no & yes & 0.1312 & 0.1345 & 0.1677 & 0.2969 & 108 \\
4 & 0.7708 & no & yes & 0.0715 & 0.2296 & 0.1094 & 0.1911 & 108 \\
5 & 0.7677 & no & yes & 0.1015 & 0.2062 & 0.1229 & 0.2037 & 108 \\
6 & 0.7256 & yes & yes & 0.0000 & 0.1484 & 0.1057 & 0.1584 & 108 \\
\bottomrule
\end{tabular}%
}
\end{table}

We rerun one-cut and adaptive surrogate markets
on six additional weak-task, headroom, and combined tail samples and check the
selected dispatches with nonlinear CPF/VSM. One-cut pricing restores 0 of 6 samples,
adaptive two-cut pricing restores 3 of 6, and three samples remain explicit
unrecovered boundaries. The restored extension samples reach VSM 0.8095,
0.8478, and 0.8841. The weak-task and combined-tail boundaries remain below
target at 0.7133, 0.7150, and 0.6840. Mean adaptive Q/headroom-reserve service
is 0.1350/0.2166 p.u.$\cdot$h with 108/432 pricing/reference CPF evaluations per
selected sample.

Table~\ref{tab:ieee33_distribution_shift_full_fd_summary} adds a
three-sample distribution-shift full finite-difference spot-check. It selects
the weak-task-tail boundary, a low-headroom tail, and a combined tail from the
fresh shifted audit, then reruns the complete finite-difference
price-response loop. Energy-only charging is VSM scarce in all three samples.
Full-FD pricing restores all three selected shifted tails:
\texttt{weak\_task\_tail\_05} rises from 0.4968 to 0.7428,
\texttt{headroom\_tail\_01} rises from 0.5058 to 0.8300, and
\texttt{combined\_tail\_00} rises from 0.4561 to 0.8249. The weak-tail
boundary that remained below target under the adaptive selected-dispatch audit
is restored by the full price-response loop, whereas the headroom-tail full-FD
margin remains below the adaptive selected-dispatch audit value of 0.8482 and
is therefore not claimed as dominance. The selected full-FD dispatches use
mean Q/headroom-reserve service of 0.1073/0.1713 p.u.$\cdot$h, 1134 total pricing CPF
evaluations, and 1742.4 s measured runtime.

\begin{table}[H]
\centering
\caption{IEEE 33-bus distribution-shift full finite-difference spot-check.}
\label{tab:ieee33_distribution_shift_full_fd_summary}
\tablepanel{%
\begin{tabular}{rllrrrrrrrr}
\toprule
Row & Sample & Family & Load scale & E req. & Headroom & Weak scale & \shortstack{Shifted\\weak} & Energy VSM & \shortstack{One-cut\\VSM} & \shortstack{Two-cut\\VSM} \\
\midrule
1 & weak tail 05 & weak-task tail & 1.1947 & 0.6809 & 0.9901 & 1.2226 & 3 & 0.4968 & 0.7128 & 0.7128 \\
2 & headroom 01 & headroom tail & 1.2676 & 0.5907 & 0.6872 & 1.0762 & 0 & 0.5058 & 0.7170 & 0.8482 \\
3 & combined 00 & combined tail & 1.2577 & 0.7001 & 0.8191 & 1.2342 & 3 & 0.4561 & 0.6662 & 0.7677 \\
\bottomrule
\end{tabular}%
}
\vspace{4pt}
\tablepanel{%
\begin{tabular}{rrrlrrrrrr}
\toprule
Row & \shortstack{Full-FD\\no-Q} & \shortstack{Full-FD\\VSM} & \shortstack{Full-FD\\feas.} & \shortstack{Full-FD\\gain} & Full-FD Q & Full-FD R & Sel. iter. & \shortstack{Pricing\\CPF evals} & Runtime s \\
\midrule
1 & 0.7303 & 0.7428 & yes & 0.0300 & 0.1208 & 0.2079 & 6 & 378 & 324.7310 \\
2 & 0.8240 & 0.8300 & yes & -0.0182 & 0.0716 & 0.1553 & 2 & 378 & 826.0458 \\
3 & 0.7404 & 0.8249 & yes & 0.0572 & 0.1294 & 0.1507 & 6 & 378 & 591.6016 \\
\bottomrule
\end{tabular}%
}
\end{table}

\begin{figure}[H]
\centering
\includegraphics[width=0.86\linewidth]{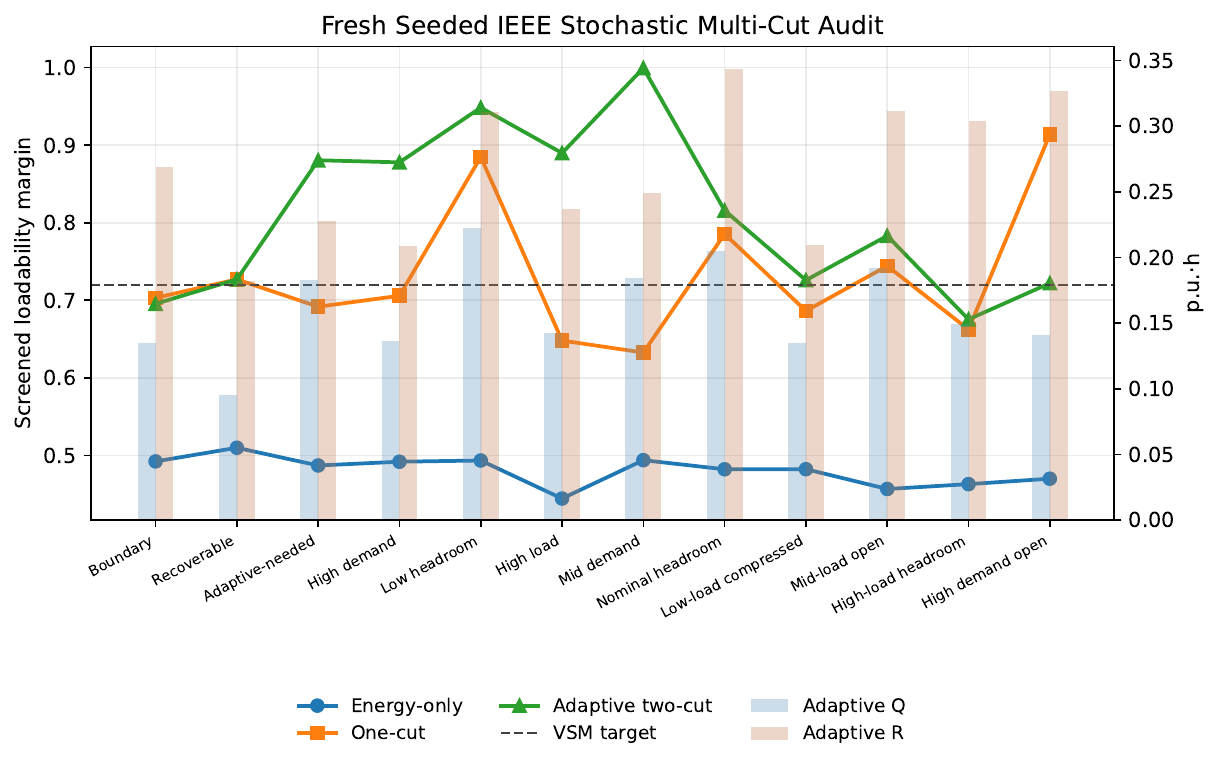}
\caption{IEEE 33-bus fresh seeded stochastic adaptive multi-cut audit. Each
selected sample reruns the surrogate market and audits the selected dispatch
with nonlinear CPF/VSM evaluation; 10 of 12 recover under adaptive pricing while
two boundary samples are improved but not restored.}
\label{fig:ieee33_fresh_stochastic_multicut}
\end{figure}

Table~\ref{tab:ieee33_fresh_stochastic_multicut_summary} and
Fig.~\ref{fig:ieee33_fresh_stochastic_multicut} then add a broader fresh seeded
selected-dispatch audit. Unlike the anchor-screen table, each of these twelve
selected samples reruns the one-cut and adaptive surrogate markets and records
the nonlinear CPF-audited loadability margin of the selected dispatches. The samples vary loading, replenishment
demand, weak-window compression, and converter headroom. One-cut pricing
restores 5 of 12 samples, while adaptive two-cut pricing restores 10 of 12. The
adaptive-needed sample rises from 0.6917 under one-cut pricing to 0.8805 under
adaptive pricing; a screen-derived high-demand sample rises from 0.7058 to
0.8778, and the high-load seeded sample rises from 0.6481 to 0.8898. The new
mid-demand draw rises from 0.6327 to 0.9994, while the fresh boundary and
high-load high-headroom samples remain below the 0.72 target at 0.6955 and
0.6754 and are reported as boundaries. Across the twelve selected samples,
adaptive pricing uses mean Q/headroom-reserve service of 0.1601/0.2648 p.u.$\cdot$h and
108/432 pricing/reference CPF evaluations per sample.

\begin{table}[H]
\centering
\caption{IEEE 33-bus fresh seeded stochastic adaptive multi-cut audit.}
\label{tab:ieee33_fresh_stochastic_multicut_summary}
\tablepanel{%
\begin{tabular}{rlrrrrrrr}
\toprule
Row & Sample & Load scale & E req. & Headroom & \shortstack{Shifted\\weak} & Energy VSM & \shortstack{One-cut\\VSM} & \shortstack{Two-cut\\VSM} \\
\midrule
1 & fresh boundary & 1.2050 & 0.6640 & 0.9000 & 3 & 0.4923 & 0.7031 & 0.6955 \\
2 & fresh recoverable & 1.2550 & 0.5947 & 0.7800 & 0 & 0.5099 & 0.7270 & 0.7270 \\
3 & fresh adaptive & 1.2180 & 0.6367 & 0.8400 & 3 & 0.4871 & 0.6917 & 0.8805 \\
4 & fresh high demand & 1.2019 & 0.6839 & 0.9102 & 3 & 0.4919 & 0.7058 & 0.8778 \\
5 & fresh low headroom & 1.1600 & 0.6575 & 0.7668 & 0 & 0.4935 & 0.8848 & 0.9483 \\
6 & fresh high load & 1.2887 & 0.5506 & 0.8711 & 3 & 0.4445 & 0.6481 & 0.8898 \\
7 & fresh mid demand & 1.2070 & 0.6230 & 0.8463 & 3 & 0.4939 & 0.6327 & 0.9994 \\
8 & fresh nominal headroom & 1.2085 & 0.6215 & 0.9565 & 0 & 0.4822 & 0.7855 & 0.8158 \\
9 & \shortstack{fresh low-load\\compressed} & 1.2257 & 0.6031 & 0.9120 & 3 & 0.4823 & 0.6863 & 0.7259 \\
10 & fresh mid-load open & 1.2176 & 0.6583 & 0.8960 & 0 & 0.4568 & 0.7442 & 0.7831 \\
11 & \shortstack{fresh high-load\\headroom} & 1.2574 & 0.6338 & 1.0500 & 3 & 0.4630 & 0.6625 & 0.6754 \\
12 & fresh high demand open & 1.2023 & 0.6811 & 0.9290 & 0 & 0.4700 & 0.9137 & 0.7220 \\
\bottomrule
\end{tabular}%
}
\vspace{4pt}
\tablepanel{%
\begin{tabular}{rllrrrrr}
\toprule
Row & One feas. & Two feas. & Two-over-one & Gap red. & Two Q & Two R & \shortstack{Two-cut\\CPF evals} \\
\midrule
1 & no & no & -0.0077 & 0.1959 & 0.1350 & 0.2685 & 108 \\
2 & yes & yes & 0.0000 & 0.1589 & 0.0952 & 0.1817 & 108 \\
3 & no & yes & 0.1888 & 0.1935 & 0.1831 & 0.2281 & 108 \\
4 & no & yes & 0.1720 & 0.2375 & 0.1365 & 0.2084 & 108 \\
5 & yes & yes & 0.0636 & 0.0810 & 0.2222 & 0.3105 & 108 \\
6 & no & yes & 0.2417 & 0.1466 & 0.1427 & 0.2365 & 108 \\
7 & no & yes & 0.3667 & -0.0695 & 0.1845 & 0.2492 & 108 \\
8 & yes & yes & 0.0303 & 0.1011 & 0.2047 & 0.3434 & 108 \\
9 & no & yes & 0.0396 & 0.2651 & 0.1350 & 0.2093 & 108 \\
10 & yes & yes & 0.0388 & 0.0604 & 0.1917 & 0.3113 & 108 \\
11 & no & no & 0.0130 & 0.2606 & 0.1491 & 0.3038 & 108 \\
12 & yes & yes & -0.1917 & 0.0160 & 0.1412 & 0.3270 & 108 \\
\bottomrule
\end{tabular}%
}
\end{table}

Table~\ref{tab:ieee33_multicut_stress_family_summary} consolidates the fresh
multi-cut selected-dispatch evidence across adversarial, distribution-shift, and
seeded stochastic stress blocks. Across 36 selected dispatches, one-cut pricing
recovers 8 cases, while adaptive two-cut pricing recovers 27 cases using
3888 pricing CPF evaluations instead of 15552 reference finite-difference
evaluations. The synthesis keeps nine adaptive two-cut boundary cases visible,
with the lowest adaptive margin at 0.6722, and records mean adaptive
Q/headroom-reserve service of 0.1437/0.2273 p.u.$\cdot$h.

\begin{table}[H]
\centering
\caption{IEEE 33-bus multi-cut selected-dispatch stress synthesis.}
\label{tab:ieee33_multicut_stress_family_summary}
\tablepanel{%
\begin{tabular}{rlrrrrr}
\toprule
Row & \shortstack{Stress\\block} & Cases & \shortstack{One-cut\\rec.} & \shortstack{Two-cut\\rec.} & \shortstack{Two-cut\\bnd.} & \shortstack{Min energy\\VSM} \\
\midrule
1 & adv core & 6 & 1 & 6 & 0 & 0.4374 \\
2 & adv extension & 6 & 1 & 3 & 3 & 0.4259 \\
3 & shift core & 6 & 1 & 5 & 1 & 0.4561 \\
4 & shift extension & 6 & 0 & 3 & 3 & 0.4356 \\
5 & seeded stochastic & 12 & 5 & 10 & 2 & 0.4445 \\
6 & all selected & 36 & 8 & 27 & 9 & 0.4259 \\
\bottomrule
\end{tabular}%
}
\vspace{4pt}
\tablepanel{%
\begin{tabular}{rrrrrrrr}
\toprule
Row & \shortstack{Min\\one-cut\\VSM} & \shortstack{Min\\two-cut\\VSM} & \shortstack{Mean\\two-cut Q} & \shortstack{Mean\\two-cut R} & \shortstack{Pricing\\CPF evals} & \shortstack{Ref. CPF\\evals} & \shortstack{Eval red.\\\%} \\
\midrule
1 & 0.6643 & 0.7207 & 0.1367 & 0.1959 & 648 & 2592 & 75.0000 \\
2 & 0.6330 & 0.6722 & 0.1273 & 0.1959 & 648 & 2592 & 75.0000 \\
3 & 0.6662 & 0.7128 & 0.1430 & 0.2260 & 648 & 2592 & 75.0000 \\
4 & 0.6387 & 0.6840 & 0.1350 & 0.2166 & 648 & 2592 & 75.0000 \\
5 & 0.6327 & 0.6754 & 0.1601 & 0.2648 & 1296 & 5184 & 75.0000 \\
6 & 0.6327 & 0.6722 & 0.1437 & 0.2273 & 3888 & 15552 & 75.0000 \\
\bottomrule
\end{tabular}%
}
\end{table}

Table~\ref{tab:ieee33_stochastic_full_fd_spotcheck_summary} adds a deliberately
limited three-sample stochastic full finite-difference spot-check. It selects
the fresh boundary, fresh recoverable, and fresh adaptive-needed samples, then
reruns the complete VSM price-response loop with fresh finite-difference CPF
marginals at every iteration. Full finite-difference pricing restores all three
samples: the boundary sample rises from 0.4923 under energy-only charging to
0.9240, the recoverable sample rises from 0.5099 to 0.7270, and the
adaptive-needed sample rises from 0.4871 to 0.9735. The boundary and
adaptive-needed full-FD margins exceed their adaptive-surrogate selected-dispatch
audits of 0.6955 and 0.8805, respectively. The spot-check samples serve all
delivery demands and use Q/headroom support; together they cost 1134 pricing
CPF evaluations and 1024.7 s measured runtime.

\begin{table}[H]
\centering
\caption{IEEE 33-bus stochastic full finite-difference spot-check.}
\label{tab:ieee33_stochastic_full_fd_spotcheck_summary}
\tablepanel{%
\begin{tabular}{rlrrrrrrr}
\toprule
Row & Sample & Load scale & E req. & Headroom & \shortstack{Shifted\\weak} & Energy VSM & \shortstack{One-cut\\VSM} & \shortstack{Two-cut\\VSM} \\
\midrule
1 & fresh boundary & 1.2050 & 0.6640 & 0.9000 & 3 & 0.4923 & 0.7031 & 0.6955 \\
2 & fresh recoverable & 1.2550 & 0.5947 & 0.7800 & 0 & 0.5099 & 0.7270 & 0.7270 \\
3 & fresh adaptive & 1.2180 & 0.6367 & 0.8400 & 3 & 0.4871 & 0.6917 & 0.8805 \\
\bottomrule
\end{tabular}%
}
\vspace{4pt}
\tablepanel{%
\begin{tabular}{rrrlrrrrrr}
\toprule
Row & \shortstack{Full-FD\\no-Q} & \shortstack{Full-FD\\VSM} & \shortstack{Full-FD\\feas.} & \shortstack{Full-FD\\gain} & Full-FD Q & Full-FD R & Sel. iter. & \shortstack{Pricing\\CPF evals} & Runtime s \\
\midrule
1 & 0.8938 & 0.9240 & yes & 0.2285 & 0.1440 & 0.1862 & 6 & 378 & 331.9728 \\
2 & 0.7270 & 0.7270 & yes & 0.0000 & 0.1630 & 0.1817 & 1 & 378 & 352.5077 \\
3 & 0.9002 & 0.9735 & yes & 0.0930 & 0.1508 & 0.1573 & 6 & 378 & 340.2217 \\
\bottomrule
\end{tabular}%
}
\end{table}

Table~\ref{tab:ieee33_stochastic_extension_full_fd_summary} then targets the
remaining stochastic selected-dispatch follow-up gap. It reruns three fresh
seeded samples that were not part of the base stochastic full-FD spot-check,
including the remaining adaptive two-cut boundary
`fresh\_seeded\_highload\_highheadroom\_08'. Full finite-difference pricing
recovers all three cases. The remaining boundary rises from 0.6754 under the
adaptive selected-dispatch audit to 0.8765 under full-FD pricing, while the
near-threshold and high-load follow-up cases reach 0.9656 and 0.8541. The
follow-up costs 1134 pricing CPF evaluations and 3911.1 s measured runtime,
with minimum full-FD Q/headroom-reserve service of 0.1063/0.1909 p.u.$\cdot$h.

\begin{table}[H]
\centering
\caption{IEEE 33-bus stochastic extension full finite-difference follow-up.}
\label{tab:ieee33_stochastic_extension_full_fd_summary}
\tablepanel{%
\begin{tabular}{rllrrrrrrrr}
\toprule
Row & Sample & \shortstack{Follow-up\\role} & Load scale & E req. & Headroom & \shortstack{Shifted\\weak} & Energy VSM & \shortstack{One-cut\\VSM} & \shortstack{Two-cut\\VSM} & \shortstack{Full-FD\\no-Q} \\
\midrule
1 & \shortstack{fresh high-load\\headroom} & remaining boundary & 1.2574 & 0.6338 & 1.0500 & 3 & 0.4630 & 0.6625 & 0.6754 & 0.8624 \\
2 & \shortstack{fresh low-load\\compressed} & near threshold & 1.2257 & 0.6031 & 0.9120 & 3 & 0.4823 & 0.6863 & 0.7259 & 0.9513 \\
3 & fresh high load & high load & 1.2887 & 0.5506 & 0.8711 & 3 & 0.4445 & 0.6481 & 0.8898 & 0.8423 \\
\bottomrule
\end{tabular}%
}
\vspace{4pt}
\tablepanel{%
\begin{tabular}{rrllrrrrrr}
\toprule
Row & \shortstack{Full-FD\\VSM} & \shortstack{full fd no\\q feasible} & \shortstack{Full-FD\\feas.} & \shortstack{Full-FD\\gain} & Full-FD Q & Full-FD R & Sel. iter. & \shortstack{Pricing\\CPF evals} & Runtime s \\
\midrule
1 & 0.8765 & yes & yes & 0.2011 & 0.1281 & 0.2247 & 6 & 378 & 1424.5127 \\
2 & 0.9656 & yes & yes & 0.2397 & 0.1709 & 0.1909 & 6 & 378 & 745.6454 \\
3 & 0.8541 & yes & yes & -0.0357 & 0.1063 & 0.2087 & 6 & 378 & 1740.9834 \\
\bottomrule
\end{tabular}%
}
\end{table}

Table~\ref{tab:ieee33_full_fd_mechanism_summary} synthesizes the complete
finite-difference spot-checks across task/headroom, adversarial,
distribution-shift, and stochastic evidence families. Across the 12 selected
IEEE full-FD cases, energy-only charging restores none, one-cut pricing
restores 2, adaptive selected-dispatch audits restore 9, the no-Q full-FD
variant restores 10, and the full Q/R full-FD price-response loop restores all
12. The aggregate minimum full-FD margin is 0.7207, the mean full-FD Q and
headroom reserve are 0.1266 and 0.1808 p.u.$\cdot$h, and the selected spot-checks
consume 4536 pricing CPF evaluations and 5481.1 s measured runtime. The table
also records that two full-FD cases remain below the corresponding adaptive
selected-dispatch audit values, preserving those as boundaries rather than
claiming full-FD dominance.

\begin{table}[H]
\centering
\caption{IEEE 33-bus full finite-difference spot-check mechanism synthesis.}
\label{tab:ieee33_full_fd_mechanism_summary}
\tablepanel{%
\begin{tabular}{rlrrrrrrr}
\toprule
Row & Family & Cases & \shortstack{Energy\\rec.} & \shortstack{One-cut\\rec.} & \shortstack{Two-cut\\rec.} & No-Q rec. & \shortstack{Full-FD\\rec.} & \shortstack{Min energy\\VSM} \\
\midrule
1 & adversarial & 3 & 0 & 0 & 3 & 1 & 3 & 0.4374 \\
2 & shifted & 3 & 0 & 0 & 2 & 3 & 3 & 0.4561 \\
3 & stochastic & 3 & 0 & 1 & 2 & 3 & 3 & 0.4871 \\
4 & task/headroom & 3 & 0 & 1 & 2 & 3 & 3 & 0.4851 \\
5 & all full-FD & 12 & 0 & 2 & 9 & 10 & 12 & 0.4374 \\
\bottomrule
\end{tabular}%
}
\vspace{4pt}
\tablepanel{%
\begin{tabular}{rrrrrrrrrr}
\toprule
Row & \shortstack{Min no-Q\\VSM} & \shortstack{Min\\full-FD\\VSM} & \shortstack{Mean FD\\gain} & Mean FD Q & Mean FD R & \shortstack{FD $\geq$\\two-cut} & \shortstack{FD $<$\\two-cut} & \shortstack{Pricing\\CPF evals} & Measured s \\
\midrule
1 & 0.5225 & 0.7207 & 0.3299 & 0.1219 & 0.1793 & 2 & 1 & 1134 & 1463.3566 \\
2 & 0.7303 & 0.7428 & 0.3130 & 0.1073 & 0.1713 & 2 & 1 & 1134 & 1742.3785 \\
3 & 0.7270 & 0.7270 & 0.3784 & 0.1526 & 0.1750 & 3 & 0 & 1134 & 1024.7022 \\
4 & 0.7309 & 0.7309 & 0.3426 & 0.1245 & 0.1974 & 3 & 0 & 1134 & 1250.7117 \\
5 & 0.5225 & 0.7207 & 0.3410 & 0.1266 & 0.1808 & 10 & 2 & 4536 & 5481.1489 \\
\bottomrule
\end{tabular}%
}
\end{table}

Table~\ref{tab:ieee33_full_fd_case_ledger} exposes the same synthesis at the
case level. It records the energy-only, adaptive selected-dispatch, no-Q
full-FD, and full Q/R full-FD margins for each selected case, and labels whether
reactive service is required for full-FD recovery or whether the no-Q variant is
already sufficient. The ledger shows that no-Q full-FD restores 10 of the 12
cases, while two adversarial high-load cases require the Q-enabled full-FD
response to recover. It also marks the two full-FD cases that remain below
their adaptive selected-dispatch audit values, keeping the comparison-boundary
qualification visible case by case.

\begin{table}[H]
\centering
\caption{Case-level ledger for selected IEEE full finite-difference spot-checks.}
\label{tab:ieee33_full_fd_case_ledger}
\tablepanel{%
\begin{tabular}{rllrrrr}
\toprule
Row & Family & Case & Energy VSM & \shortstack{Two-cut\\VSM} & \shortstack{Full-FD\\no-Q} & \shortstack{Full-FD\\VSM} \\
\midrule
1 & task/headroom & task-boundary & 0.4941 & 0.7085 & 0.8697 & 0.8830 \\
2 & task/headroom & headroom & 0.5264 & 0.7309 & 0.7309 & 0.7309 \\
3 & task/headroom & combined & 0.4851 & 0.8648 & 0.8914 & 0.9193 \\
4 & adversarial & adv headroom high & 0.4675 & 0.8636 & 0.8817 & 0.9037 \\
5 & adversarial & adv weak high & 0.4573 & 0.7207 & 0.7088 & 0.7207 \\
6 & adversarial & adv combined extreme & 0.4374 & 0.8032 & 0.5225 & 0.7274 \\
7 & shifted & weak tail 05 & 0.4968 & 0.7128 & 0.7303 & 0.7428 \\
8 & shifted & headroom 01 & 0.5058 & 0.8482 & 0.8240 & 0.8300 \\
9 & shifted & combined 00 & 0.4561 & 0.7677 & 0.7404 & 0.8249 \\
10 & stochastic & fresh boundary & 0.4923 & 0.6955 & 0.8938 & 0.9240 \\
11 & stochastic & fresh recoverable & 0.5099 & 0.7270 & 0.7270 & 0.7270 \\
12 & stochastic & fresh adaptive & 0.4871 & 0.8805 & 0.9002 & 0.9735 \\
\bottomrule
\end{tabular}%
}
\vspace{4pt}
\tablepanel{%
\begin{tabular}{rlllrrr}
\toprule
Row & \shortstack{Recovery\\path} & Q needed & \shortstack{FD $<$\\two-cut} & Full-FD Q & Full-FD R & Runtime s \\
\midrule
1 & no-Q full-FD & no & no & 0.1220 & 0.2135 & 435.2092 \\
2 & no-Q full-FD & no & no & 0.1155 & 0.2040 & 367.3074 \\
3 & no-Q full-FD & no & no & 0.1360 & 0.1747 & 448.1951 \\
4 & no-Q full-FD & no & no & 0.1120 & 0.1511 & 478.9233 \\
5 & Q/R full-FD & yes & no & 0.1278 & 0.2160 & 473.8354 \\
6 & Q/R full-FD & yes & yes & 0.1260 & 0.1707 & 510.5979 \\
7 & no-Q full-FD & no & no & 0.1208 & 0.2079 & 324.7310 \\
8 & no-Q full-FD & no & yes & 0.0716 & 0.1553 & 826.0458 \\
9 & no-Q full-FD & no & no & 0.1294 & 0.1507 & 591.6016 \\
10 & no-Q full-FD & no & no & 0.1440 & 0.1862 & 331.9728 \\
11 & no-Q full-FD & no & no & 0.1630 & 0.1817 & 352.5077 \\
12 & no-Q full-FD & no & no & 0.1508 & 0.1573 & 340.2217 \\
\bottomrule
\end{tabular}%
}
\end{table}

The IEEE boundary follow-up ledger then maps all existing selected-dispatch
audits to the full-FD spot-check rows. It covers 39 selected-dispatch cases
across task/headroom, seeded stochastic, adversarial, and distribution-shift
families. Ten adaptive surrogate cases remain below the target; existing
full-FD spot-checks and targeted follow-ups cover all ten of those adaptive
boundaries and recover eight of ten, while two unrecovered adversarial
extension outcomes remain explicit.

Of the 39 cases, 21 also have a full FD run. All 21 used positive
reactive support and reserve under the combined tariff. With the reactive payment set to zero, 17 of the 21 cases met the
target, including one that fell short under the combined tariff. Two high-load adversarial cases and one combined distribution-shift
case required the reactive payment among the tested FD variants.

Table~\ref{tab:ieee33_multifactor_adaptive_multicut_summary} then makes the
multi-factor selected-dispatch coverage explicit. It re-aggregates the 39
task/headroom, seeded stochastic, adversarial, and distribution-shift selected
cases by load, weak-route demand, system-demand, headroom, compressed-window,
and replenishment axes. The selected set includes 19 high-load cases, 17
weak-route demand-surge cases, 19 low-headroom cases, and 32 compressed weak
window cases. Across all 39 cases, one-cut pricing restores 9/39 cases whereas the
adaptive two-cut audit restores 29/39; the 10 remaining adaptive boundaries all
have full-FD follow-up outcomes.

\begin{table}[H]
\centering
\caption{IEEE 33-bus multi-factor selected-dispatch adaptive multi-cut synthesis.}
\label{tab:ieee33_multifactor_adaptive_multicut_summary}
\tablepanel{%
\begin{tabular}{rlrrrrr}
\toprule
Row & Factor & Cases & \shortstack{One-cut\\rec.} & \shortstack{Two-cut\\rec.} & \shortstack{Two-cut\\bnd.} & FD follow. \\
\midrule
1 & all selected & 39 & 9 & 29 & 10 & 21 \\
2 & high load & 19 & 3 & 13 & 6 & 14 \\
3 & weak-route surge & 17 & 2 & 10 & 7 & 10 \\
4 & system surge & 12 & 3 & 6 & 6 & 7 \\
5 & low headroom & 19 & 6 & 16 & 3 & 9 \\
6 & \shortstack{compressed weak\\windows} & 32 & 3 & 22 & 10 & 18 \\
7 & high replenishment & 16 & 3 & 10 & 6 & 9 \\
8 & two-cut boundary & 10 & 0 & 0 & 10 & 10 \\
9 & one-cut boundary & 30 & 0 & 20 & 10 & 19 \\
\bottomrule
\end{tabular}%
}
\vspace{4pt}
\tablepanel{%
\begin{tabular}{rrrrrrr}
\toprule
Row & Bnd. FD & \shortstack{Min\\two-cut\\VSM} & \shortstack{mean\\adaptive\\gain over\\one cut} & \shortstack{Mean\\two-cut Q} & \shortstack{Mean\\two-cut R} & \shortstack{Pricing\\CPF evals} \\
\midrule
1 & 10 & 0.6722 & 0.0811 & 0.1436 & 0.2275 & 4212 \\
2 & 6 & 0.6722 & 0.0765 & 0.1281 & 0.2082 & 2052 \\
3 & 7 & 0.6722 & 0.0484 & 0.1322 & 0.2107 & 1836 \\
4 & 6 & 0.6780 & 0.0242 & 0.1378 & 0.2247 & 1296 \\
5 & 3 & 0.6722 & 0.0820 & 0.1278 & 0.2020 & 2052 \\
6 & 10 & 0.6722 & 0.0966 & 0.1399 & 0.2154 & 3456 \\
7 & 6 & 0.6780 & 0.0399 & 0.1307 & 0.2125 & 1728 \\
8 & 10 & 0.6722 & 0.0110 & 0.1363 & 0.2312 & 1080 \\
9 & 10 & 0.6722 & 0.0980 & 0.1429 & 0.2227 & 3240 \\
\bottomrule
\end{tabular}%
}
\end{table}

The adversarial extension full-FD follow-up in
Table~\ref{tab:ieee33_adversarial_extension_full_fd_summary} reruns the three
adversarial extension adaptive boundaries with the full finite-difference
price-response loop. The adv-highload-weak-task-fresh,
adv-mid-axis-highload-fresh, and adv-mid-axis-midload-fresh cases return
full-FD VSM 0.6792, 0.7194, and 0.8361. The Q-enabled full-FD response recovers
1/3 cases, while the no-Q variant recovers 2/3 cases.
The targeted follow-up uses 1029 CPF pricing evaluations and 1208.0 s measured
runtime, with mean full-FD Q/R service 0.1265/0.2092 p.u.$\cdot$h.

\input{tables/ieee33_adversarial_extension_full_fd_summary.tex}

The adversarial extension boundary diagnosis in
Table~\ref{tab:ieee33_adversarial_extension_boundary_diagnosis} classifies the
same three full-FD follow-up rows. The adv-highload-weak-task-fresh case is a
hard task/headroom boundary because no-Q VSM 0.6675 and Q-enabled full-FD VSM
0.6792 both remain below the 0.72 threshold. The
adv-mid-axis-highload-fresh case is a Q-payment response tension case: no-Q
clears the threshold at 0.7330, but the Q-enabled selected response is a
near-threshold miss at 0.7194, with gap -0.0006. The
adv-mid-axis-midload-fresh case is recovered by both no-Q and Q-enabled full-FD,
at 0.8234 and 0.8361.

\input{tables/ieee33_adversarial_extension_boundary_diagnosis.tex}

The distribution-shift extension full-FD follow-up in
Table~\ref{tab:ieee33_distribution_shift_extension_full_fd_summary} reruns the
three distribution-shift extension adaptive boundaries with the full
finite-difference price-response loop. The combined-tail-01, weak-task-tail-02,
and combined-tail-05 cases recover with full-FD VSM 0.7229, 0.7432, and
0.7570; the no-Q variant recovers two of the three cases, so only
combined-tail-01 needs the Q-enabled full-FD response in this extension family.
The targeted follow-up uses 1029 CPF pricing evaluations and 2966.8 s measured
runtime, with mean full-FD Q/R service 0.1299/0.2053 p.u.$\cdot$h.

\input{tables/ieee33_distribution_shift_extension_full_fd_summary.tex}

\subsection{Runtime profile}

Table~\ref{tab:ieee33_runtime_evaluation_ledger_summary} compares the
cost of refreshing sensitivities. The seven-pass FD reference uses 378
pricing evaluations per case. A single pass uses 54, and two passes
use 108. For the adaptive sweeps, the eight-pass reference uses 432
evaluations. The four groups of three FD runs each took
1024.7 to 1742.4~s for 1134 pricing evaluations. These times depend on
the case and the execution environment.

\begin{figure}[H]
\centering
\includegraphics[width=0.82\linewidth]{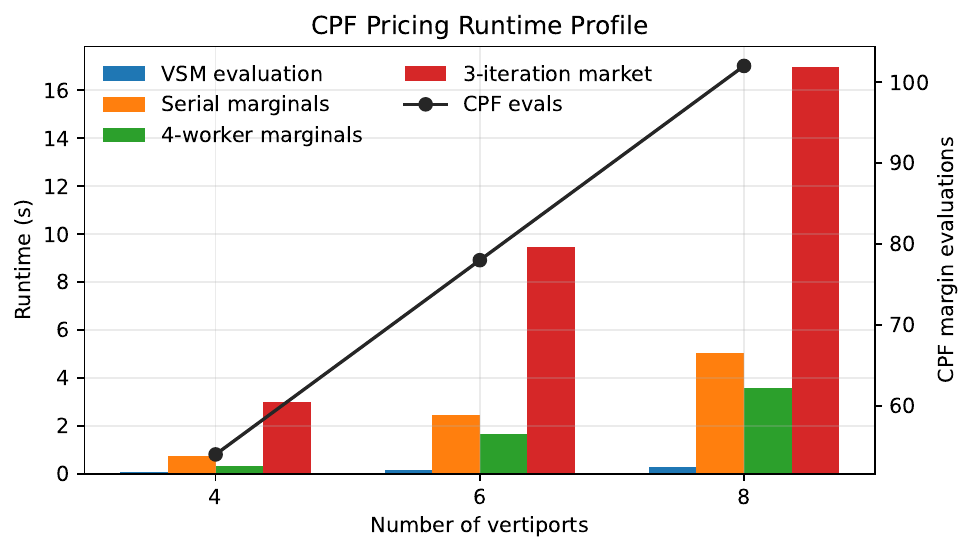}
\caption{Runtime profile of CPF-based VSM pricing.}
\label{fig:scalability}
\end{figure}

Table~\ref{tab:scalability_summary} and Fig.~\ref{fig:scalability} then report
runtime scaling. The lower-level fleet-flow LP is inexpensive; the bottleneck is
finite-difference CPF marginal pricing. For $|\mathcal P|$ vertiports and $T$
periods, one marginal-price pass requires $T+2|\mathcal P|T$ loadability-margin
evaluations: one base time-series evaluation and two single-time perturbations
for each vertiport-time pair. This suggests two implementation paths: parallel
CPF evaluations and surrogate affine loadability cuts for market iteration.
Table~\ref{tab:parallel_runtime_summary} reports a measured multiprocessing
benchmark for the independent CPF perturbations. The largest 8-vertiport case
achieves a positive four-worker speedup and exactly matches the serial marginal
results. The measured speedup is intentionally reported rather than an ideal
projection: process-launch and data-transfer overhead make small cases
sublinear, but the largest case confirms that the CPF marginal loop is
parallelizable without changing the pricing signal.

\input{tables/ieee33_runtime_evaluation_ledger_summary.tex}
\begin{table}[H]
\centering
\caption{Runtime profile of CPF-based VSM pricing.}
\label{tab:scalability_summary}
\tablepanel{%
\begin{tabular}{rrrrrrr}
\toprule
Ports & LP cand. & CPF evals & VSM eval s & Marg. s & 3-it. s & \shortstack{Mean\\$|d\lambda/dP|$} \\
\midrule
4 & 36 & 54 & 0.0913 & 0.7519 & 3.0018 & 0.1757 \\
6 & 54 & 78 & 0.1789 & 2.4525 & 9.4789 & 0.2200 \\
8 & 72 & 102 & 0.2693 & 5.0370 & 16.9754 & 0.1650 \\
\bottomrule
\end{tabular}%
}
\end{table}
\input{tables/parallel_runtime_summary.tex}

\section{Discussion and Limitations}

The value of moving a recharge task depends on the other services available
at its original site. In the compact benchmark, a fixed resource with reactive
support and reserve reaches a margin of 1.1593. For the 33-bus active-only
comparison, the fixed resource falls short of the target and the mobile
fleet meets it. This distinction matters when assessing whether access to
another vertiport justifies a detour.

The reported margins describe steady-state loading along specified paths.
The screen can stop at a voltage floor, a numerical failure, or a Jacobian
threshold. Agreement with selected predictor-corrector traces supports its
use in the tested cases. The results give no dynamic stability guarantee.
The continuous allocation also allows a fleet to divide replenishment
among sites. The single-port experiment tests one restriction on this
flexibility, while aircraft sequencing and vertiport congestion remain open.

The lower-level optimality checks apply to fixed prices. The upper-level
iteration uses approximate sensitivities and finite candidate selection,
so equilibrium and global optimality remain unproved. The 39 stress cases
are selected scenarios. Their recovery counts describe this set and cannot
be interpreted as probabilities for future operations.

\section{Conclusion}

Pricing the effect of charging on loadability enabled the fleet to shift
energy between vertiports and allocate inverter capacity while meeting
its task requirements. In the four-vertiport case, the combined response
raised the minimum margin from 0.9146 to 1.1577. On the 33-bus feeder,
moving 0.31 of the 0.53 p.u.$\cdot$h demand under a common active-power price
raised the margin from 0.6488 for fixed sites to 0.7381 for flexible sites,
crossing the 0.72 target.

The one-cut procedure met the target in 9 of 39 cases and the adaptive
two-cut procedure in 29 of 39. Recomputing sensitivities at every iteration recovered
eight of the ten remaining cases. The two failures illustrate the need to
check each proposed schedule against the nonlinear loading path. Future
work should determine when to refresh sensitivities and how congestion
at alternative vertiports affects the flexibility available in practice.

\bibliographystyle{unsrt}
\bibliography{references}
\end{document}